\documentclass{article} % For LaTeX2e
\usepackage{iclr2027_conference,times}
\iclrfinalcopy
\usepackage{braket}
\usepackage{hyperref}
\usepackage{url}
\usepackage{amsmath,amssymb,amsthm,mathtools,bm}
\usepackage{booktabs}
\usepackage{array}
\usepackage{enumitem}
\usepackage{xcolor}
\usepackage{microtype}
\usepackage{graphicx}
\usepackage{tikz}
\usetikzlibrary{arrows.meta,positioning,calc,fit,backgrounds}
\usepackage[capitalize,noabbrev]{cleveref}
\usepackage{aliascnt}

\usepackage{algorithm}
\usepackage{algorithmic}
\theoremstyle{plain}
\newtheorem{theorem}{Theorem}[section]

\newaliascnt{proposition}{theorem}
\newtheorem{proposition}[proposition]{Proposition}
\aliascntresetthe{proposition}
\crefname{proposition}{Proposition}{Propositions}

\newaliascnt{lemma}{theorem}
\newtheorem{lemma}[lemma]{Lemma}
\aliascntresetthe{lemma}
\crefname{lemma}{Lemma}{Lemmas}

\newaliascnt{corollary}{theorem}
\newtheorem{corollary}[corollary]{Corollary}
\aliascntresetthe{corollary}
\crefname{corollary}{Corollary}{Corollaries}

\theoremstyle{definition}
\newaliascnt{definition}{theorem}

\aliascntresetthe{definition}
\crefname{definition}{Definition}{Definitions}

\crefname{assumption}{Assumption}{Assumptions}

\theoremstyle{remark}
\newaliascnt{remark}{theorem}
\newtheorem{remark}[remark]{Remark}
\aliascntresetthe{remark}
\crefname{remark}{Remark}{Remarks}

\newcommand{\CurB}[1]{\left\{#1\right\}}

\newcommand{\trace}[1]{\text{tr}\left(#1\right)}
\newcommand{\ptrace}[2]{\text{tr}_{#1}\left(#2\right)}

  \newcommand{\cA}{\ensuremath{{\mathcal A}}}
  \newcommand{\cB}{\ensuremath{{\mathcal B}}}

  \newcommand{\cE}{\ensuremath{{\mathcal E}}}

  \newcommand{\cL}{\ensuremath{{\mathcal L}}}

  \newcommand{\cP}{\ensuremath{{\mathcal P}}}
  \newcommand{\cQ}{\ensuremath{{\mathcal Q}}}
  \newcommand{\cR}{\ensuremath{{\mathcal R}}}
  \newcommand{\cS}{\ensuremath{{\mathcal S}}}

  \newcommand{\cV}{\ensuremath{{\mathcal V}}}

  \newcommand{\bbR}{\mathbb{R}}

  \newcommand{\bbZ}{\mathbb{Z}}
  
\newcommand{\Vector}[1]{\overrightarrow{#1}}
\newcommand{\vtheta}{\Vector{\theta}}

\newcommand{\commutator}[2]{\left[#1, #2\right]}

\newcommand{\norm}[1]{\left\|#1\right\|}

\newcommand{\EXP}[1]{\mathbb{E}\left[#1\right]}

\renewcommand{\outer}[2]{\left|#1\right>\left<#2\right|}

\DeclareMathOperator{\supp}{supp}

\newcommand{\op}{\mathrm{op}}
\newcommand{\wt}{\operatorname{wt}}

\newcommand{\Ran}{\operatorname{Ran}}
\newcommand{\Ker}{\operatorname{Ker}}

\title{Localizing SLD Geometry for Measurement-Efficient Quantum Natural Gradient under Circuit Noise}

\author{Md Mobasshir Arshed Naved, Wenbo Xie, Wojciech Szpankowski \& Ananth Grama  \\
Department of Computer Science\\
Purdue University\\
West Lafayette, IN, USA \\
\texttt{\{naved,xie401,szpan\}@purdue.edu, ayg@cs.purdue.edu} \\
}

\begin{document}
\maketitle

\begin{abstract}
Variational quantum circuits generally produce mixed states in the presence of circuit noise. Quantum natural gradient (QNG) accounts for this mixed-state geometry using the symmetric-logarithmic-derivative (SLD) quantum Fisher information matrix, whose direct estimation can exceed practical circuit-shot budgets. Tractable QNG approximations developed for pure states do not directly provide this geometry, while mixed-state approaches often use more accessible surrogates, such as the Hilbert--Schmidt metric. We propose an approach to approximate the SLD geometry using local reductions of the noisy state. We define graph-local physical windows of radius $r$ and restrict the local SLD score space within each window to centered Pauli strings of weight at most $k_S$. We assemble the local SLD metrics across fixed parameter blocks to obtain a block-local approximation. Increasing $r$ or $k_S$ yields nested approximation hierarchies, and the complete centered Pauli score space recovers the exact reduced-state SLD metric when no score-space regularization is used. For finite-shot implementation, we estimate the score-Gram and response matrices using local Pauli and parameter-shift measurements without reconstructing the reduced states. We derive finite-shot metric-estimation error bounds and show that, under fixed-locality assumptions, a sufficient metric-estimation cost scales as $O(n\log n)$ for fixed accuracy and confidence. We also establish convergence of the regularized finite-shot update to a stationary neighborhood of the noisy objective under standard stochastic-optimization assumptions. Experiments on noisy variational quantum eigensolver (VQE) instances for the Heisenberg model show improved convergence per cumulative shot compared with SGD, Adam, and approximate mixed-state QNG baselines under matched finite-shot budgets.

\end{abstract}

\section{Introduction}
\label{sec:intro}

Variational quantum algorithms (VQAs) combine parameterized quantum circuits with classical optimization to solve problems in quantum simulation, optimization, and machine learning \citep{cerezo2021variational,bharti2022noisy}. Natural gradient based optimization accounts for the geometry of a parameterized model rather than treating its parameters as Euclidean coordinates~\citep{amari1998natural}. Quantum natural gradient (QNG) applies this idea to families of quantum states~\citep{stokes2020quantum}. For ideal unitary circuits, this geometry is described by the Fubini--Study metric. Noisy circuits generally produce mixed states, for which the symmetric-logarithmic-derivative (SLD) quantum Fisher geometry is used~\citep{braunstein1994statistical,petz1996geometries}. Estimating the full SLD quantum Fisher information matrix (QFIM), however, may require substantially more circuit measurements than estimating the gradient. 
Current QNG methods either focus on pure-state geometry or replace the mixed-state SLD metric with a more accessible surrogate. In this paper, we take a different approach that restricts the SLD variational problem itself to local physical windows and score spaces. This yields a controlled and systematically refinable approximation to mixed-state SLD geometry that can be estimated from local Pauli measurements within a practical finite-shot budget.

We localize the SLD variational problem to radius-$r$ windows in the circuit interaction graph and, within each window, restrict the local score space to centered Pauli strings of weight at most $k_S$. Thus, $r$ controls the physical scope, while $k_S$ controls the local score space; increasing either gives a nested metric hierarchy. We characterize the localization error through an exact SLD-score residual and show that the complete centered Pauli score space recovers the exact reduced-state SLD metric before regularization. We then restrict each local metric to a fixed parameter block and assemble the resulting blocks into a block-diagonal preconditioner. The parameter partition determines the metric couplings that are retained.

For finite-shot implementation, we estimate each local metric from local Pauli and parameter-shift measurements without reconstructing the reduced state. We derive concentration and stability bounds for the resulting regularized estimator. When $r$, $k_S$, and the score-space regularization are fixed and the physical windows and parameter blocks are uniformly bounded with $n_B=O(n)$, a sufficient metric-estimation shot cost is $O\left( \frac{n}{\varepsilon^2} \log\frac{n}{\delta}\right)$ for operator-norm error at most $\varepsilon$ with probability at least $1-\delta$. For dense interaction graphs, where fixed-radius windows may grow with the system size, this bound no longer applies, although fixed $k_S$ still restricts the score-space to bounded weight Pauli strings. We also establish convergence of the regularized finite-shot update to a stationary neighborhood of the noisy objective under standard stochastic-optimization assumptions.

% The linear scaling result applies when fixed-radius windows remain bounded as % the system size grows, as in bounded-degree local interaction graphs. On dense % graphs, a fixed-radius window can grow with the full system, and the linear % guarantee no longer applies. A fixed $k_S$ still limits the number of retained % scores to polynomial growth in the window size, providing a separate % reduction from the complete Pauli score space. 

Numerically, we compare the block-local approximation with the full SLD-QFIM on a smaller noisy Heisenberg VQE instance where the full metric is tractable, and study finite-shot optimization on a larger instance. At the higher tested noise strengths, the block-local metric is closer to the full SLD-QFIM than the tested mixed-state surrogates. Under matched cumulative shot budgets, block-local SLD-QNG achieves the lowest mean energy over most of the shared budget range compared to SGD, Adam, Koczor HS-QNG, and WA-QNG. 
% A matched local Hilbert--Schmidt control further provides evidence that the reduced-state SLD construction contributes beyond the shared local block-diagonal architecture. 
Although our experiments use parameter-independent gate-local Pauli--Lindblad noise, the geometric construction applies to general differentiable mixed-state families satisfying the SLD support condition and is not tied to a particular noise model. The method optimizes the noisy objective directly rather than removing the noise. This can be integrated with other approaches to error mitigation~\citep{naved2026robust}.

%The remainder of the paper is organized as follows: \Cref{sec:related} reviews related work and \cref{sec:setup} introduces the mixed-state SLD geometry used throughout the paper. \Cref{sec:local-sld,sec:theory} develop the block-local construction and its finite-shot guarantees. \Cref{sec:experiments} presents numerical results, followed by concluding remarks in \cref{sec:discussion}.

% The local-SLD construction itself is not tied to Pauli noise and is formulated
% for general differentiable mixed-state families satisfying the SLD support
% condition. For the parameter-shift implementation, we require the noise
% channels to remain fixed when a variational angle is shifted. In the numerical
% benchmarks, we specialize to parameter-independent gate-local sparse
% Pauli--Lindblad noise, which provides a hardware-relevant testbed and admits
% stochastic Pauli-trajectory simulation without explicit density-matrix
% propagation.
% The finite-shot estimator is noise-model agnostic and uses local Pauli score measurements. For the numerical benchmarks, we specialize to parameter-independent gate-local sparse Pauli-Lindblad noise.

% We develop the local-SLD construction for general differentiable noisy
% mixed-state circuit families. 
\section{Related Work}
\label{sec:related}

Quantum natural gradient (QNG) leverages the geometry of the parametrized quantum circuit for optimization~\citep{stokes2020quantum}. For ideal unitary circuits, this geometry is described by the Fubini–Study metric.
\citet{stokes2020quantum} introduced a block-diagonal approximation to the pure-state Fubini--Study metric. Random natural gradient replaces the quantum metric with a classical Fisher metric obtained from random measurements~\citep{kolotouros2024random}. For noisy and nonunitary circuits, \citet{koczor2022quantum} proposed approximations to mixed-state quantum Fisher geometry based on Hilbert--Schmidt overlaps. Weighted Approximate QNG (WA-QNG) incorporates the objective Hamiltonian by combining weighted Hilbert--Schmidt metrics of local reduced states; its experiments use exact expectation values and metric tensors in noise-free circuits~\citep{shi2026weighted}. The measurement cost of metric-aware variational algorithms has also been analyzed~\citep{van2021measurement}, while simultaneous-perturbation methods provide reduced-cost QFIM estimates~\citep{gacon2021simultaneous}. These methods reduce the cost of estimating or applying a metric but do not introduce the physical-locality and score-space hierarchies considered here.

Local recovery of quantum Fisher information from finite subsystems and restricted operations has also been studied in quantum metrology~\citep{plodzien2026operator}. In our setting, the SLD variational problem is restricted to graph-local physical windows and local score spaces. This gives explicit physical-locality and score-space hierarchies for natural-gradient optimization, together with a finite-shot estimator. The resulting local Pauli measurements are related to target-aware observable-estimation and classical-shadow methods~\citep{huang2020predicting,huang2021efficient,hadfield2022measurements}.
\section{Background and Setup}
\label{sec:setup}

\subsection{Circuit model and noisy variational family}

We consider an $n$-qubit variational circuit with $p$ trainable parameters $\vtheta\in\bbR^p$, composed of fixed gates and trainable Pauli rotations
\begin{align*}
    U_j(\theta_j)=\exp(i\theta_jG_j),\qquad G_j^2=I,
\end{align*}
where $G_j\in\{I,X,Y,Z\}^{\otimes n}$ is the Pauli-string generator of the $j$-th trainable gate. In the presence of noise, the circuit is described by the completely positive, trace-preserving (CPTP) map $\cE_\eta(\vtheta)$, with output $\rho_\eta(\vtheta)=\cE_\eta(\vtheta)(\rho_{\rm in})$, where $\eta$ denotes the fixed noise parameters. We assume that the noise channels have no explicit dependence on $\vtheta$, so the standard parameter-shift rule remains valid~\citep{schuld2019evaluating}. The resulting state $\rho_\eta(\vtheta)$ is generally mixed even when the input state $\rho_{\rm in}$ is pure. For a cost Hamiltonian $H$, the noisy objective is given by:
\begin{align}
    C_\eta(\vtheta) &= \trace{H\rho_\eta(\vtheta)},
    \label{eq:objective}
\end{align}
with gradient $g_\eta=\nabla C_\eta(\vtheta)$. 

% When the noise channels are independent of the variational parameters, \cref{eq:generic-pauli-rotation} gives
% \begin{equation}
%     (g_\eta)_j= \partial_j C_\eta(\vtheta)
%     =
%     C_\eta(\vtheta+\tfrac{\pi}{4}e_j)
%     -
%     C_\eta(\vtheta-\tfrac{\pi}{4}e_j),
%     \label{eq:theory-parameter-shift}
% \end{equation}
% where $e_j$ is the $j$-th standard basis vector in parameter space.

\subsection{Mixed-state SLD geometry}
\label{sec:sld-geometry}

Since the noisy circuit output is generally mixed, we use the SLD quantum Fisher geometry~\citep{braunstein1994statistical,petz1996geometries}. For fixed noise parameters $\eta$, we write $\rho(\vtheta)=\rho_\eta(\vtheta)$ or simply $\rho$ when the dependence on
$\vtheta$ is clear. Let $T_j=\partial_j\rho(\vtheta)$ denote the tangent operator for parameter $\theta_j$.
For the objective in \cref{eq:objective}, $(g_\eta)_j=\trace{H T_j}$. The SLD superoperator associated with $\rho$ acts on an operator $L$ as
\begin{align*}
    \cR_\rho(L) = \frac12(\rho L+L\rho).
\end{align*}
The SLD operator for parameter $\theta_j$ is a Hermitian operator $S_j$ satisfying
\begin{align}
    T_j=\cR_\rho(S_j) =\frac12(\rho S_j+S_j\rho).
    \label{eq:sld-equation}
\end{align}
We use the standard SLD support condition $T_j\in\Ran(\cR_\rho)$, so the SLD equation is solvable. For full-rank states this is automatic and the rank-deficient case is discussed in \cref{app:sld-details}. We write $S_j=\cR_\rho^+(T_j)$, where $+$ denotes the Moore--Penrose pseudoinverse. The corresponding SLD-QFIM is given by
\begin{align*}
    F^{\rm SLD}_{j\ell} = \frac12\trace{\rho\CurB{S_j,S_\ell}} = \trace{T_jS_\ell}.
\end{align*}
The equivalence of the two forms is shown in \cref{sld_derivation}.

For a real parameter direction $v\in\bbR^p$, write $T(v)= \sum_jv_jT_j$ and $S(v)= \sum_jv_jS_j$. The $\rho$-weighted bilinear form between Hermitian operators $L_1$ and $L_2$ is defined by
\begin{align*}
    \langle L_1,L_2\rangle_\rho = \trace{L_1\cR_\rho(L_2)} = \frac12\trace{\rho(L_1L_2+L_2L_1)}, \qquad \norm{L_1}_\rho^2 = \langle L_1,L_1\rangle_\rho.
\end{align*} 
When $\rho$ is rank deficient, $\norm{\cdot}_\rho$ is a seminorm. By linearity of $\cR_\rho$ and \cref{eq:sld-equation}, we have $T(v)=\cR_\rho(S(v))$. Then
\begin{align*}
    v^\top F^{\rm SLD}v = \trace{T(v)S(v)} = \trace{\cR_\rho(S(v))S(v)} = \norm{S(v)}_\rho^2 \ge 0.
\end{align*}
The same quantity can also be written variationally.
\begin{lemma}[SLD variational principle]
\label{lem:sld-var}
For every real parameter direction $v$,
\begin{align*}
    v^\top F^{\rm SLD}v = \max_{L=L^\dagger} \CurB{ 2\trace{T(v)L} - \trace{\rho L^2}}.
\end{align*}
\end{lemma}

The proof is given in \cref{app:sld-var-proof}.

\section{Local reduced-state SLD geometry}
\label{sec:local-sld}

\begin{figure}[t]
    \centering
    \includegraphics[width=\linewidth]{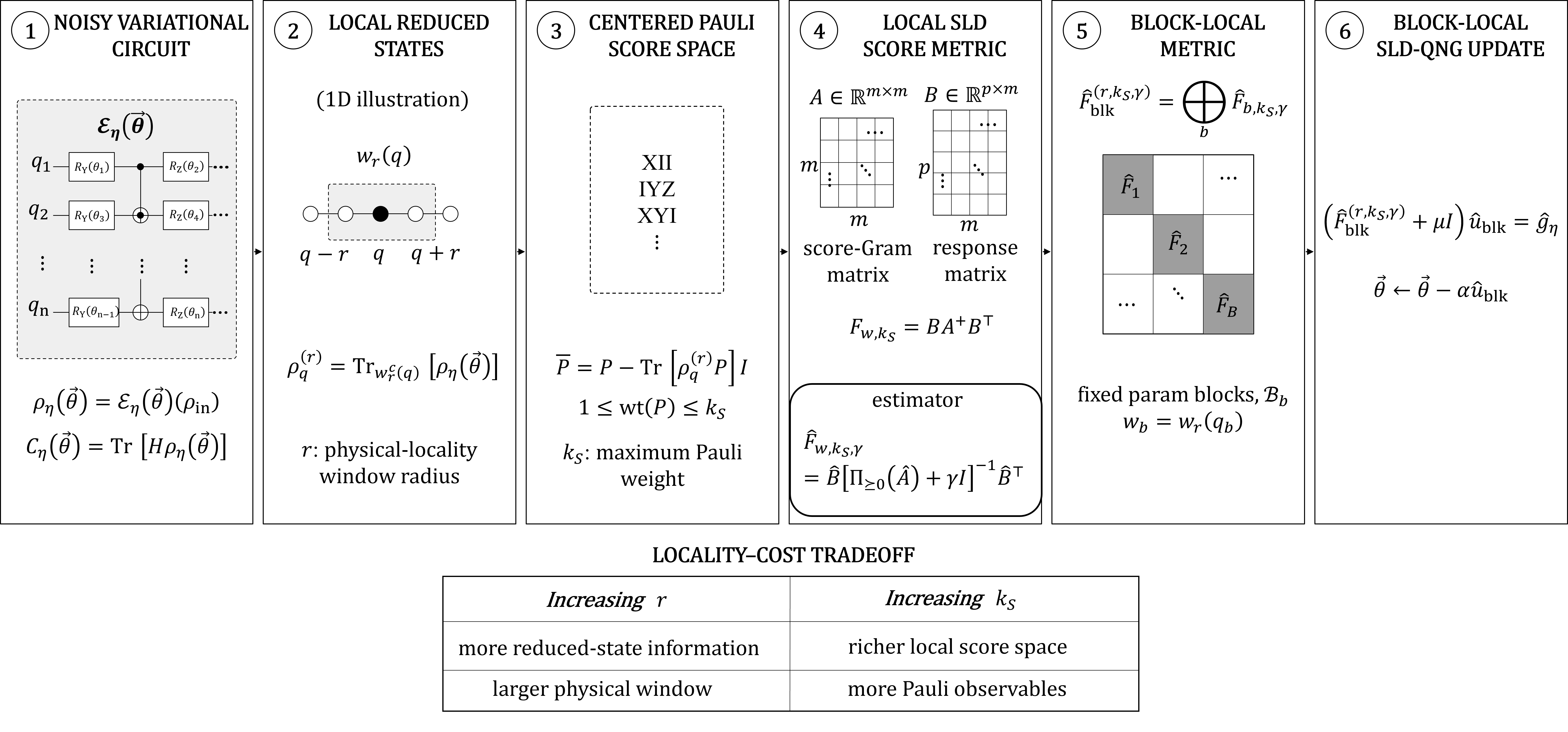}
    \caption{ Overview of the proposed block-local SLD-QNG construction. Radius $r$ controls the physical reduced-state window, $k_S$ the local Pauli score space, $\gamma$ the score-space ridge, and $\mu$ the final parameter-space ridge.}
    \label{fig:local-sld}
\end{figure}

The exact global SLD-QFIM can become expensive to construct as the system size grows. We restrict the SLD variational problem in \cref{lem:sld-var} to operators supported on small physical windows. This gives the SLD geometry of the corresponding reduced states~\citep{plodzien2026operator}. Within each window, we keep a finite set of centered Pauli scores and retain only the parameter couplings within each block. The resulting block-local SLD-QNG construction is summarized in \cref{fig:local-sld}.

\subsection{Local reduced-state hierarchy}

Let $\Gamma=(V,E)$ denote the interaction graph of the circuit, with $V=\CurB{1,\ldots,n}$ and $\CurB{q,q'}\in E$ whenever a two-qubit gate acts on qubits $q$ and $q'$. For $q\in V$ and $r\in\bbZ_{\ge0}$, define the radius-$r$ physical window by
\begin{align*}
    w_r(q) = \CurB{ q'\in V: \operatorname{dist}_{\Gamma}(q,q')\le r}.
\end{align*}
These windows satisfy $w_r(q)\subseteq w_{r+1}(q)$. For a one-dimensional nearest-neighbor circuit, this reduces to $w_r(q) = \CurB{q-r,\ldots,q+r} \cap \CurB{1,\ldots,n}$ .
Let $w_r^c(q)=V\setminus w_r(q)$. The reduced state and tangents are given by
\begin{align*}
    \rho_q^{(r)} &= \ptrace{w_{r}^{c}(q)}{\rho}, & T_{j,q}^{(r)} &= \ptrace{w_{r}^{c}(q)}{T_j}.
\end{align*}
The reduced tangents satisfy $T_{j,q}^{(r)}\in\Ran(\cR_{\rho_q^{(r)}})$ whenever $T_j\in\Ran(\cR_\rho)$ holds (see \cref{lem:reduced-support}). The corresponding reduced-state SLD operators are $S_{j,q}^{(r)} = \cR_{\rho_q^{(r)}}^+ \bigl(T_{j,q}^{(r)}\bigr)$, with SLD-QFIM entries $\bigl[F_q^{(r)}\bigr]_{j\ell} =\trace{T_{j,q}^{(r)}S_{\ell,q}^{(r)}}$. Although $\rho_q^{(r)}$ acts only on $w_r(q)$, it can depend on all $p$ circuit parameters. So $F_q^{(r)}\in\bbR^{p\times p}$. The restriction to parameter blocks is introduced later. Since the SLD quantum Fisher information is monotone under CPTP maps~\citep{petz1996monotone}, the nested physical windows give the following hierarchy.
\begin{theorem}[Nested local-SLD hierarchy]
\label{thm:local-hierarchy}
For every qubit $q$ and radius $r\in\bbZ_{\ge0}$,
\begin{align*}
    0 \preceq F_q^{(r)} \preceq F_q^{(r+1)} \preceq F^{\rm SLD}.
\end{align*}
\end{theorem}

Larger windows retain monotonically more of the SLD geometry, but the radius needed for a given approximation accuracy depends on the circuit and the resulting noisy state.

Let $\cA_{\rm global}$ be the real space of Hermitian operators on the full system, and define the local subspace
\begin{align*}
    \cA_{q,r} = \CurB{ L_{w_r(q)}\otimes I_{w_r^c(q)}:L_{w_r(q)}=L_{w_r(q)}^\dagger}.
\end{align*}

\begin{theorem}[Exact localization residual]
\label{thm:localization-residual}
For every parameter direction $v$,
\begin{align*}
    v^\top \left( F^{\rm SLD}-F_q^{(r)} \right)v = \min_{L\in\cA_{q,r}}
    \norm{S(v)-L}_\rho^2.
\end{align*}
\end{theorem}

The localization error in direction $v$ is the smallest residual obtained by approximating $S(v)$ with an operator supported on the physical window. Proofs of both results are given in \cref{app:local-hierarchy-proof,app:localization-residual-proof}.

\subsection{Local score representation}

Fix a local window $w=w_r(q)$, and write $\rho_{w}=\rho_q^{(r)}$, $T_{j,w}=T_{j,q}^{(r)}$ and $S_{j,w}=S_{j,q}^{(r)}$. Let $\CurB{P_a}_{a=1}^{m_w}$ be a set of nonidentity Pauli strings supported on $w$. Since $\rho_w$ is a density operator and $\trace{\rho_w}=1$, we have $\trace{T_{j,w}} = \partial_j\trace{\rho_w} = 0$, so an identity component does not affect the tangent response. The local SLD equation also gives $\trace{\rho_wS_{j,w}} = \trace{T_{j,w}} = 0$. We therefore center the Pauli strings so that they lie in the zero-$\rho_w$-mean subspace containing the local SLDs:
\begin{align}
    \overline P_a = P_a-\trace{\rho_wP_a}I.
    \label{eq:centered-score}
\end{align}

The centered operators are Hermitian and define the restricted local score space
\begin{align}
    \cV_w = \operatorname{span}_{\bbR} \CurB{ \overline P_1,\ldots,\overline P_{m_w} }.
    \label{eq:local-score-space}
\end{align}

For $T_w(v)=\sum_jv_jT_{j,w}$, applying \cref{lem:sld-var} to the reduced family on $w$ and restricting $L$ to $\cV_w$ gives
\begin{align*}
    v^\top F_{\cV_w}v = \max_{L\in\cV_w} \CurB{ 2\trace{T_w(v)L} -\trace{\rho_wL^2}}.
\end{align*}

Define the response and score-Gram matrices by
\begin{align}
    B_{ja} &=  \trace{T_{j,w}\overline P_a} =\trace{T_{j,w}P_a}, & A_{aa'} &= \frac12 \trace{ \rho_{w} \CurB{\overline P_a,\overline P_{a'}}}.
    \label{eq:AB-local}
\end{align}

\begin{theorem}[Restricted local SLD]
\label{thm:restricted-local}
The SLD variational problem restricted to $\cV_w$ yields the metric
\begin{align*}
    F_{\cV_{w}} = BA^+B^\top, \qquad 0 \preceq F_{\cV_{w}} \preceq F_{w}^{\rm SLD}.
\end{align*}
Here $A^+$ is the Moore--Penrose pseudoinverse of the score-Gram matrix $A$. The matrix $F_{w}^{\rm SLD}$ denotes the exact SLD-QFIM of the reduced family on $w$. In particular, $F_{w}^{\rm SLD}=F_q^{(r)}$ when $w=w_r(q)$.
\end{theorem}

Thus the restricted metric can be computed from $A$ and $B$ without explicitly computing the local SLD operators, as in moment-matrix Fisher bounds ~\citep{gessner2020multiparameter}. The proof is given in \cref{app:restricted-local-proof} and uses the range compatibility shown in \cref{lem:range-compat}.

\paragraph{Full Pauli score space.} If $\CurB{P_a}_{a=1}^{m_w}$ contains all nonidentity Pauli strings on $w$, each local SLD can be expanded in the corresponding centered Pauli operators. The restricted metric then equals the exact reduced SLD metric:
\begin{align*}
    BA^+B^\top = F_{w}^{\rm SLD}.
\end{align*}
The proof is given in \cref{app:complete-pauli}. On $|w|$ qubits, the full Pauli score space contains $4^{|w|}-1$ nonidentity Pauli labels. For an interior radius-one window in one dimension, $|w|=3$, giving $63$ labels.

\paragraph{Score-space truncation.} To control the score-space dimension, we retain only Pauli strings of weight
at most $k_S$. Let $\cS_{w,k_S} = \CurB{ P:\supp(P)\subseteq w,1\le\wt(P)\le k_S}$ denote this set, where $\supp(P)$ and $\wt(P)$ are the support and Pauli weight of $P$. Centering the retained Pauli strings as in \cref{eq:centered-score} gives the score space
\begin{align*}
    \cV_{w,k_S} = \operatorname{span}_{\bbR} \CurB{\overline P : P\in\cS_{w,k_S}}.
\end{align*}
The number of retained score labels is $|\cS_{w,k_S}| = \sum_{s=1}^{\min\CurB{k_S,|w|}} \binom{|w|}{s}3^s$.
Let $F_{w,k_S}=F_{\cV_{w,k_S}}$, with $A_{k_S}$ and $B_{k_S}$ denoting its score-Gram and response matrices. Since $\cV_{w,k_S}\subseteq\cV_{w,k_S+1}$, the metrics increase in Loewner order and recover $F_w^{\rm SLD}$ once $k_S\ge |w|$; see \cref{prop:score-hierarchy}.

\subsection{Block-local geometry}

We next impose a separate approximation in parameter space. The parameter blocks determine which metric couplings are retained, while $r$ determines the physical window used to construct each block. Let $\CurB{\cB_b}_{b=1}^{n_B}$ be a disjoint partition of the trainable parameters, and assign each block an anchor qubit $q_b$. We keep this partition fixed as $r$ varies. For each block, let $w_b = w_r(q_b)$. The block-local metric is given by:
\begin{align*}
    F_{\rm blk}^{(r,k_S)} = \bigoplus_{b=1}^{n_B} \left[F_{w_b,k_S} \right]_{\cB_b\cB_b} \succeq 0.
\end{align*}

For the depth-$d$ hardware-efficient ansatz used in our experiments, we take $n_B=n$, $q_b=b$, and
\begin{align}
    \cB_b = \CurB{ \theta_{Y,b,\ell}, \theta_{Z,b,\ell}}_{\ell=1}^{d}.
    \label{eq:param-block}
\end{align}
Thus $|\cB_b|=2d$. Other fixed parameter partitions are compatible with the construction, but we do not study their selection here.

To separate physical localization from parameter blocking, define the global and localized block-diagonal metrics, respectively, by
\begin{align*}
    F_{\rm BD}^{\rm global}&= \bigoplus_{b=1}^{n_B} \left[ F^{\rm SLD}\right]_{\cB_b\cB_b}, &
    F_{\rm blk}^{(r)} &= \bigoplus_{b=1}^{n_B} \left[ F_{q_b}^{(r)} \right]_{\cB_b\cB_b}.
    % \label{eq:block-local-exact}
\end{align*}
For these exact local blocks,
\begin{align*}
    F^{\rm SLD} - F_{\rm blk}^{(r)} &= \underbrace{ F^{\rm SLD} - F_{\rm BD}^{\rm global}}_{E_{\rm cross}} + \underbrace{ F_{\rm BD}^{\rm global} - F_{\rm blk}^{(r)}}_{E_{\rm loc}^{(r)}}.
    % \label{eq:error-decomp}
\end{align*}
Here $E_{\rm cross}$ contains the couplings removed by the parameter blocks, while $E_{\rm loc}^{(r)}\succeq0$ is the error caused by using reduced
physical windows. By \cref{prop:block-hierarchy}, $E_{\rm loc}^{(r+1)} \preceq E_{\rm loc}^{(r)}$, whereas $E_{\rm cross}$ is independent of $r$. Similarly, applying \cref{prop:score-hierarchy} to each block gives $F_{\rm blk}^{(r,k_S)} \preceq F_{\rm blk}^{(r,k_S+1)} \preceq F_{\rm blk}^{(r)}$. Thus increasing $r$ cannot increase the physical-localization error, while increasing $k_S$ captures more of the local SLD geometry within each physical window.

% We use the resulting block-local geometry to precondition the noisy-objective
% gradient:
% \begin{align}
%     u_{\rm blk} =\left(F_{\rm blk}^{(r,k_S)}+ \mu I\right)^{-1} g_\eta, \qquad \mu>0.
%     \label{eq:block-local-update}
% \end{align}
% Here $\mu$ is the parameter-space ridge used to stabilize the final preconditioning solve.
% We use the resulting block-local metric to precondition the noisy-objective gradient:
% \begin{align}
%     u_{\rm blk} = \left( F_{\rm blk}^{(r,k_S,\gamma)} + \mu I \right)^{-1}g_\eta, \qquad \mu>0.
%     \label{eq:block-local-update}
% \end{align}

\section{Block-local SLD-QNG and finite-shot implementation}
\label{sec:theory}

We now describe the finite-shot estimation of the block-local metric and the
resulting QNG update. For block $\cB_b$ with $w_b=w_r(q_b)$, let $A_{b,k_S}$ denote the score-Gram matrix and $B_{b,k_S}$ the response matrix restricted to the parameters in $\cB_b$. The unregularized and regularized block metrics are
\begin{align*}
    F_{b,k_S} &= \left[ F_{w_b,k_S} \right]_{\cB_b\cB_b} =
    B_{b,k_S}A_{b,k_S}^{+}B_{b,k_S}^{\top}, &
    F_{b,k_S,\gamma} &= B_{b,k_S} \left( A_{b,k_S}+\gamma I \right)^{-1} B_{b,k_S}^{\top}, \quad \gamma>0.
\end{align*}

The ridge $\gamma$ stabilizes the score-space inversion, and its bias relative to the pseudoinverse metric is bounded in \cref{prop:score-ridge}. 

We estimate $A_{b,k_S}$ from local product-Pauli measurements and $B_{b,k_S}$ from parameter-shift measurements, and denote the resulting estimates by $\widehat A_{b,k_S}$ and $\widehat B_{b,k_S}$. Although the population score-Gram matrix satisfies $A_{b,k_S}\succeq0$, its finite-shot estimate need not be positive semidefinite. We therefore use
\begin{align}
    \widehat F_{b,k_S,\gamma} = \widehat B_{b,k_S} \left[ \Pi_{\succeq0} \left( \widehat A_{b,k_S} \right) +\gamma I\right]^{-1} \widehat B_{b,k_S}^{\top}.
    \label{eq:finite-shot-local-metric}
\end{align}
Here $\Pi_{\succeq0}$ denotes projection onto the positive-semidefinite matrices. We assemble the population and estimated block-local metrics as
\begin{align*}
    F_{\rm blk}^{(r,k_S,\gamma)} &= \bigoplus_{b=1}^{n_B} F_{b,k_S,\gamma}, &
    \widehat F_{\rm blk}^{(r,k_S,\gamma)} &= \bigoplus_{b=1}^{n_B} \widehat F_{b,k_S,\gamma}.
\end{align*}
The finite-shot direction and parameter update are
\begin{align*}
    \left( \widehat F_{\rm blk}^{(r,k_S,\gamma)} +\mu I \right) \widehat u_{\rm blk} &= \widehat g_\eta, & \vtheta &\leftarrow \vtheta-\alpha\widehat u_{\rm blk}.
\end{align*}
Here $\widehat u_{\rm blk}$ is the finite-shot block-local preconditioned direction, $\alpha>0$ is the step size and $\mu>0$ stabilizes the parameter update.

We refresh the metric every $R_{\rm ref}$ iterations and reuse its most recent value between refreshes. Compatible measurement data may be reused across overlapping windows and between response and gradient estimation. Further details are given in \cref{app:finite-shot-details}. \Cref{alg:block-local-sld} summarizes the procedure.

\paragraph{Finite-shot error.}
At a metric-refresh iteration, let $\epsilon_{A,b}=\norm{\widehat A_{b,k_S}-A_{b,k_S}}_{\op}$, $\epsilon_{B,b} =\norm{\widehat B_{b,k_S}-B_{b,k_S}}_{\op}$ and $\beta_b = \norm{B_{b,k_S}}_{\op}$. The resulting block error satisfies
\begin{align*}
    \norm{ \widehat F_{b,k_S,\gamma} - F_{b,k_S,\gamma} }_{\op} \le
    \frac{ 2\beta_b\epsilon_{B,b} + \epsilon_{B,b}^{2}}{\gamma} +
    \frac{ 2\beta_b^{2}\epsilon_{A,b} }{\gamma^{2}}.
\end{align*}
The proof and concentration bounds are given in \cref{app:finite-shot-details}.

\paragraph{Resource scaling.}
Since the block-local metric is a direct sum, its operator-norm error is the largest block error. Suppose $r$, $k_S$, and $\gamma>0$ are fixed independently of $n$, $\max_b|w_r(q_b)|=O(1)$, the parameter blocks have bounded size and $n_B=O(n)$. Then, for any $\varepsilon,\delta\in(0,1)$, there exists a local product-Pauli measurement schedule with shot cost $N_{\rm geom} = O\left( \frac{n}{\varepsilon^2} \log\frac{n}{\delta}\right)$ that estimates the regularized block-local metric to operator-norm error at most $\varepsilon$ with probability at least $1-\delta$. The hidden constant depends on the fixed local window and score-space sizes, the block size and powers of $\gamma^{-1}$. The full statement and proof are given in \cref{cor:fixed-locality-scaling}.

If the metric is refreshed every $R_{\rm ref}$ iterations, a conservative average shot cost per iteration is $N_{\rm iter}^{\rm SLD} = N_{\rm grad} + \frac{ N_{\rm geom} }{R_{\rm ref}}$, where
$N_{\rm grad}$ is the cost of a gradient-only iteration. Compatible measurement reuse can further reduce this cost (see \cref{app:measurement_reuse}).

\paragraph{Convergence.}
For fixed noise parameters $\eta$, let $\widehat F_{\rm blk}^{t}$ denote the most recently refreshed block-local metric at iteration $t$, and set $M_t=\widehat F_{\rm blk}^{t}+\mu I$. Write the gradient estimate as $\widehat g_\eta^t=\nabla C_\eta(\vtheta^t)+\xi_t$. Since $\widehat F_{\rm blk}^{t}\succeq0$, we have $M_t\succeq\mu I$. The score ridge and the bounded empirical Pauli responses also give
\begin{align*}
    M_t \preceq \Lambda_{\max}I, \qquad \Lambda_{\max} 
    = \mu + \frac{4}{\gamma} \max_b \CurB{ |\cB_b| |\cS_{w_b,k_S}|}.
\end{align*}

\begin{theorem}[Convergence to a stationary neighborhood]
\label{thm:stationary-convergence}
Assume that $C_\eta$ is $L_C$-smooth and bounded below by $C_{\inf}$. Suppose that for $t=0,\ldots,t_{\max}-1$,
\begin{align*}
    \EXP{\xi_t \mid \vtheta^t,M_t} &= 0, & \EXP{ \norm{\xi_t}_2^2 \mid \vtheta^t,M_t } &\le
    \sigma_{g_\eta}^2.
\end{align*}
If $0<\alpha\le\mu/L_C$, then
\begin{align*}
    \min_{0\le t<t_{\max}} \EXP{\norm{ \nabla C_\eta(\vtheta^t)}_2^2} \le
    \frac{ 2\Lambda_{\max} \left( C_\eta(\vtheta^0)-C_{\inf} \right)}{\alpha t_{\max}}
    + \frac{ L_C\alpha\Lambda_{\max} }{\mu^2} \sigma_{g_\eta}^2.
\end{align*}
\end{theorem}

The theorem gives convergence to a stationary neighborhood of the noisy objective $C_\eta$ in expected squared gradient norm. With exact gradients, the variance term vanishes. The proof and other details are given in \cref{app:convergence}.
\section{Numerical Experiments}
\label{sec:experiments}
\paragraph{Experimental setup.}
% \TODO{Add finite shot plots, noisy variant, ablations}
We study a VQE~\citep{peruzzo2014variational} for the ground-state energy of the one-dimensional Heisenberg model,
\begin{align*}
    H = \sum_{i=0}^{n-2} \left( X_iX_{i+1} +Y_iY_{i+1}+Z_iZ_{i+1} \right),
\end{align*}
with open boundary conditions. The variational circuit is a nearest-neighbor hardware-efficient ansatz (HEA) with $R_Y$ and $R_Z$ rotations and CNOT entangling gates, repeated for $d$ layers. We use parameter independent gate-local Pauli--Lindblad noise with $\eta$ denoting the common Pauli-generator rate (details in \cref{app:noise-model}). For block-local SLD-QNG, the rotation parameters associated with each qubit form a fixed parameter block. Block $\cB_b$ is assigned the physical window $w_r(q_b)$ and a centered Pauli score space with maximum weight $k_S$. Unless stated otherwise, block-local SLD-QNG uses $r=1$ and $k_S=3$; because a radius-one window contains at most three qubits, this gives the complete Pauli score space within each window.  We evaluate both population-level approximation to the full SLD-QFIM and finite-shot optimization performance. We compare against Koczor HS-QNG ~\citep{koczor2022quantum} and WA-QNG~\citep{shi2026weighted}, with SGD and Adam additionally included in the finite-shot optimization experiments.

% We compare against SGD, Adam, the Hilbert--Schmidt QNG method of \citet{koczor2022quantum}, and WA-QNG~\citep{shi2026weighted}. All methods optimize the same native noisy objective, and are compared at matched cumulative shot budgets.

% \paragraph{Evaluation regimes.} At $n=6$ and $d=4$, we can construct the full mixed-state SLD-QFIM exactly. We use it to measure metric error and update direction agreement and to quantify the effects of parameter blocking, physical localization, and score-space truncation. We then consider larger systems under finite-shot budgets, where constructing the full SLD-QFIM is no longer practical.

\begin{figure}[ht]
    \centering
    \includegraphics[width=\linewidth]
    {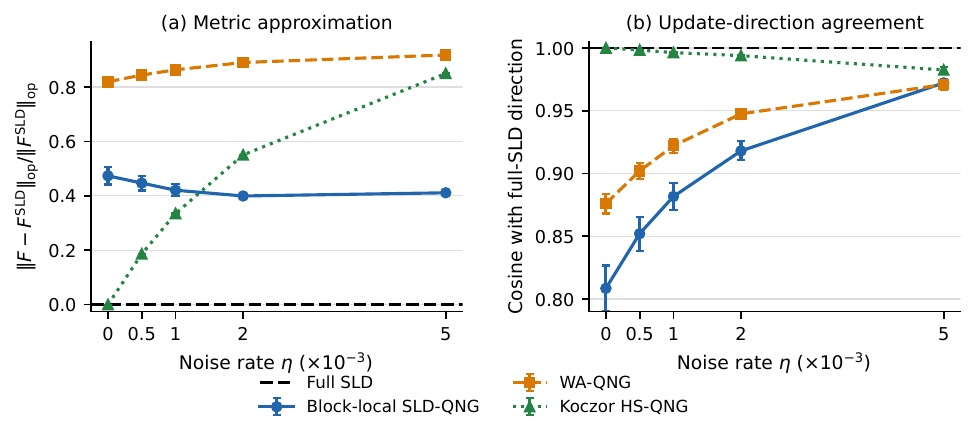}
    \caption{
    Approximation quality for the $6$-qubit, depth-$4$ circuit over $10$ random parameter initializations. (a) Relative operator-norm error w.r.t the full SLD-QFIM. (b) Cosine similarity with the regularized full-SLD update direction. The dashed black lines mark the exact full-SLD reference: zero error in (a) and unit cosine similarity in (b). Error bars show the standard error of the mean. All metrics are evaluated exactly, without finite-shot sampling.}
    \label{fig:approx-quality}
\end{figure}

\begin{figure}[ht]
    \centering
    \includegraphics[width=\linewidth]
    {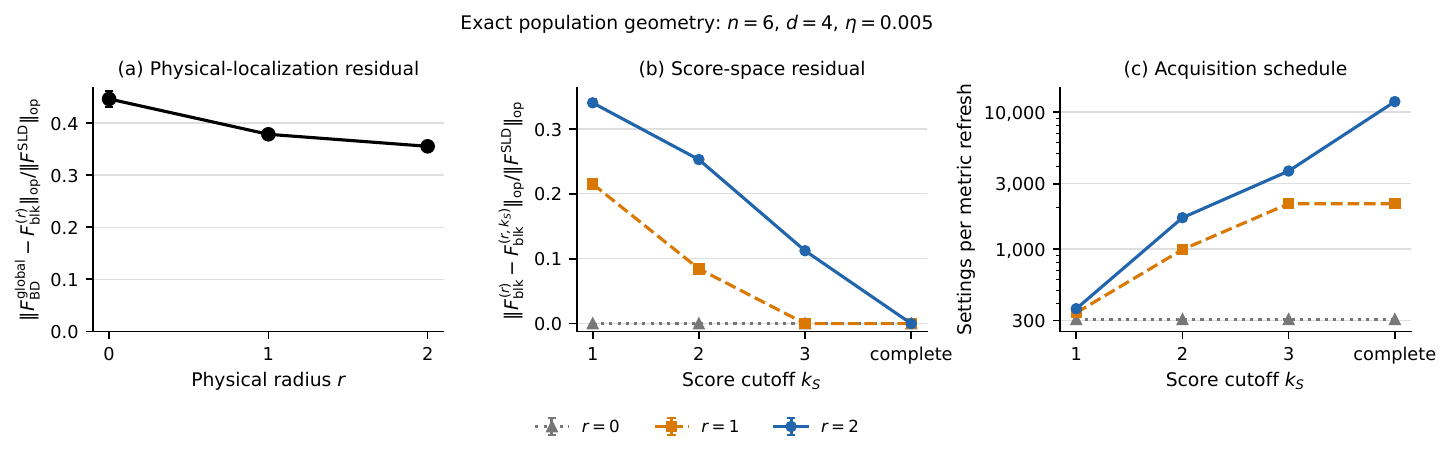}
    \caption{
    Effects of physical localization and score-space truncation for the $6$-qubit, depth-$4$ circuit at $\eta=0.005$ over $10$ parameter initializations. (a) Physical-localization residual versus $r$, using the exact reduced-state SLD metric within each window. (b) Score-space residual versus $k_S$ for $r=0,1,2$. (c)  Measurement settings per metric refresh for a conservative independent-block product-Pauli schedule. Compatible settings across overlapping windows are not merged. Error bars show the standard error of the mean.}
    \label{fig:rk-hierarchy}
\end{figure}

\paragraph{Approximation quality.}
At $n=6$ and $d=4$, we construct the full mixed-state SLD-QFIM exactly and evaluate population-level approximation errors over $10$ random parameter initializations. We measure metric error by $\norm{F-F^{\rm SLD}}_{\op}/\norm{F^{\rm SLD}}_{\op}$, where $F$ denotes the approximate metric, and direction agreement by the cosine similarity with the regularized full-SLD direction. At $\eta=0$, the rescaled Hilbert--Schmidt metric used by Koczor HS-QNG coincides with the full SLD-QFIM, while the block-local metric retains localization and parameter-blocking error. As noise makes the state mixed, the Hilbert--Schmidt metric no longer coincides with the SLD-QFIM. Block-local SLD-QNG has the smallest metric error among the tested methods for $\eta\ge0.002$ under
both uniform and tested nonuniform rates; see \cref{fig:approx-quality,fig:random-rate-quality}. At $\eta=0.005$, the errors are $0.4110\pm0.0045$, $0.9173\pm0.0026$, and $0.8494\pm0.0009$ for block-local SLD-QNG, WA-QNG, and Koczor HS-QNG, respectively. Their update-direction cosines are $0.9722\pm0.0024$, $0.9709\pm0.0041$, and $0.9825\pm0.0027$. The lower operator-norm error shows that the block-local metric is closer to the full SLD-QFIM, while all three methods produce directions closely aligned with the full-SLD update. At the same noise strength, the cross-block residual $E_{\rm cross}$ has relative operator norm $0.1543\pm0.0086$. \Cref{fig:rk-hierarchy} separates the two local approximation mechanisms. The physical-localization residual decreases from $0.4461$ at $r=0$ to $0.3783$ at $r=1$ and $0.3552$ at $r=2$. At $r=1$, the score-space residual decreases from $0.2151$ for $k_S=1$ to $0.0844$ for $k_S=2$ and vanishes for $k_S=3$, which spans the complete Pauli score space on a radius-one window. This monotonic behavior is consistent with the hierarchies in \cref{prop:block-hierarchy,prop:score-hierarchy}. \Cref{fig:rk-hierarchy}(c) shows the associated increase in the number of circuit--measurement settings for the conservative independent-block construction.

\paragraph{Finite-shot optimization.}
We use a $12$-qubit, depth-$6$ circuit with common gate-local Pauli--Lindblad generator rate $\eta=0.0005$. All methods optimize the same noisy objective and are compared at matched cumulative shot budgets. All metric-based methods refresh their metric every $R_{\rm ref}=10$ iterations. Energy, gradient, and metric-estimation shots are all included in the cumulative shot count.

\begin{figure}[h]
    \centering
    \includegraphics[width=\linewidth]{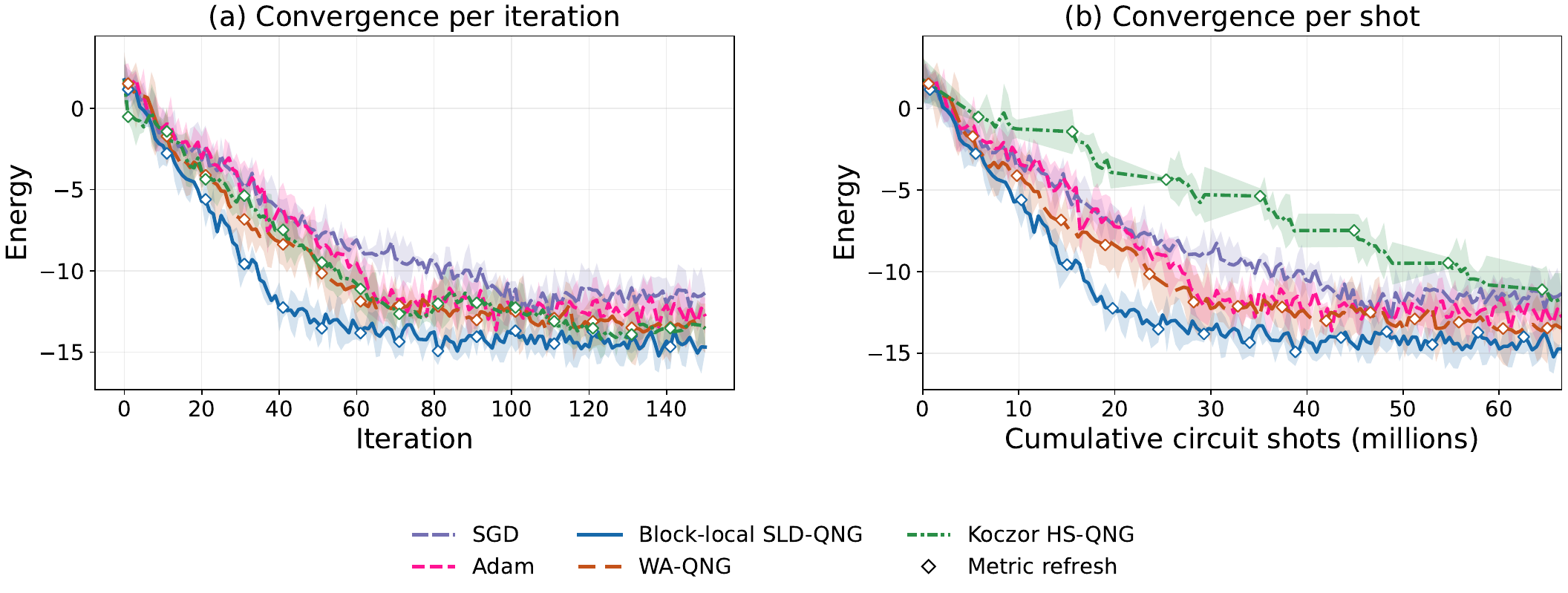}
    \caption{
    Finite-shot VQE optimization for the $12$-qubit, depth-$6$ Heisenberg instance over $8$ random seeds. (a) Energy versus iteration. (b) Energy versus cumulative executed circuit shots, restricted to the largest budget reached by all methods. Diamond symbols mark metric refreshes and shaded regions show pointwise $95\%$ confidence intervals. The exact noiseless ground-state reference is $-20.568363$.
    }
    \label{fig:finite-shot-convergence}
\end{figure}

As shown in \cref{fig:finite-shot-convergence}(a), block-local SLD-QNG reaches low energies in fewer iterations. Koczor HS-QNG catches up significantly later, while WA-QNG lies between block-local SLD-QNG and the first-order methods. WA-QNG performs well despite its larger SLD-metric error; this is consistent with its use of a Hamiltonian-aware local geometry rather than a direct approximation to the full SLD-QFIM \citep{shi2026weighted}. The cumulative-shot comparison in \cref{fig:finite-shot-convergence}(b) also accounts for metric-estimation cost. Block-local SLD-QNG maintains the lowest mean energy over most of the common shot range. Koczor HS-QNG eventually reaches a similar energy per iteration but requires substantially more shots. Additional controls include a matched local-HS comparison in \cref{app:local-metric-control}, noise-strength and transverse-field Ising experiments in \cref{app:additional-finite-shot}, and a shot-free oracle comparison isolating $E_{\rm cross}$ in \cref{app:sld-oracle-control}.

% A matched local-HS control is reported in \cref{app:local-metric-control}, additional noise-strength and transverse-field Ising controls are reported in \cref{app:additional-finite-shot} and a shot-free oracle comparison isolating $E_{\rm cross}$ is reported in \cref{app:sld-oracle-control}.

% Additional noise-strength and transverse-field Ising controls are reported in \cref{app:additional-finite-shot}.

% These results show that block-local SLD-QNG retains effective geometry-aware updates while substantially reducing the measurement cost of dense mixed-state metric estimation.

\section{Discussion} 
\label{sec:discussion} 

Our results show that localizing the SLD variational problem provides a controlled approximation to mixed-state SLD geometry while reducing measurement cost. Increasing the physical radius $r$ or score-space cutoff $k_S$ reduces the corresponding approximation error. At the higher tested noise strengths, the block-local metric is closer to the full SLD-QFIM than the tested surrogates. Under matched cumulative shot budgets, block-local SLD-QNG also reaches the lowest mean energy over most of the shared budget range. Metric fidelity remains relevant, but it does not alone determine optimization performance, which also depends on the gradient, regularization, inverse-metric action, and in the finite-shot setting, the cost and error of estimating the metric. The matched local-HS control in \cref{app:local-metric-control} provides evidence that the reduced-state SLD construction
contributes beyond the shared local block-diagonal architecture.

The $O(n\log n)$ metric-estimation bound requires bounded physical windows and parameter blocks. The finite-shot bound uses a conservative independent-block schedule, while compatible measurement reuse can reduce the practical cost. Parameter blocking still removes cross-block couplings, even when the local score space is complete. The convergence guarantee applies to the noisy objective and also covers measurement reuse under a bounded conditional-bias assumption in \cref{thm:reuse-convergence}. Adaptive choices of $r$ and $k_S$, ansatz- or problem-dependent parameter blocks, and integration with error-mitigation methods remain open directions.

\subsection*{AI use statement}
% Generative AI tools were used for language editing and phrasing assistance, as well as code debugging and assistance with checking mathematical derivations. All outputs were independently reviewed and verified by the authors, who take full responsibility for the content of this work.

Generative AI tools were used for language editing, code debugging and limited implementation assistance, checking mathematical derivations, and limited feedback on experimental methodology. They were also used to prepare initial drafts of the Introduction and Discussion, which were substantially revised by the authors. All AI-assisted material was reviewed and verified by the authors, who take full responsibility for the content of this work.

\subsection*{Ethics statement}

This work does not involve human subjects, personal data, or sensitive datasets, and we do not identify ethical concerns specific to this study.

\subsection*{Reproducibility statement}
Proofs of all theoretical results are given in \cref{app:sld,app:local-sld-proofs,app:finite-shot-details,app:convergence}. The finite-shot estimators, concentration bounds, and measurement-reuse details are provided in \cref{app:finite-shot-details}, with the optimization procedure summarized in \cref{app:algorithm}. The noise model, experimental configurations, baseline definitions, hyperparameters and shot accounting used in the numerical experiments are provided in \cref{app:noise-model,app:experimental-configurations,app:baseline-metrics,app:optimization-hyperparameters,app:finite-shot-accounting,app:local-metric-control,app:additional-finite-shot,app:sld-oracle-control}. Code will be released upon publication.

\bibliography{ref}

@article{hadfield2022measurements,
  title={Measurements of quantum Hamiltonians with locally-biased classical shadows},
  author={Hadfield, Charles and Bravyi, Sergey and Raymond, Rudy and Mezzacapo, Antonio},
  journal={Communications in Mathematical Physics},
  volume={391},
  number={3},
  pages={951--967},
  year={2022},
  publisher={Springer}
}

@article{huang2021efficient,
  title={Efficient estimation of Pauli observables by derandomization},
  author={Huang, Hsin-Yuan and Kueng, Richard and Preskill, John},
  journal={Physical review letters},
  volume={127},
  number={3},
  pages={030503},
  year={2021},
  publisher={APS}
}

@article{stokes2020quantum,
  title={Quantum natural gradient},
  author={Stokes, James and Izaac, Josh and Killoran, Nathan and Carleo, Giuseppe},
  journal={Quantum},
  volume={4},
  pages={269},
  year={2020},
  publisher={Verein zur F{\"o}rderung des Open Access Publizierens in den Quantenwissenschaften}
}

@article{peruzzo2014variational,
  title={A variational eigenvalue solver on a photonic quantum processor},
  author={Peruzzo, Alberto and McClean, Jarrod and Shadbolt, Peter and Yung, Man-Hong and Zhou, Xiao-Qi and Love, Peter J and Aspuru-Guzik, Al{\'a}n and O’brien, Jeremy L},
  journal={Nature communications},
  volume={5},
  number={1},
  pages={4213},
  year={2014},
  publisher={Nature Publishing Group UK London}
}

@article{schuld2019evaluating,
  title={Evaluating analytic gradients on quantum hardware},
  author={Schuld, Maria and Bergholm, Ville and Gogolin, Christian and Izaac, Josh and Killoran, Nathan},
  journal={Physical Review A},
  volume={99},
  number={3},
  pages={032331},
  year={2019},
  publisher={APS}
}

@article{huang2020predicting,
  title={Predicting many properties of a quantum system from very few measurements},
  author={Huang, Hsin-Yuan and Kueng, Richard and Preskill, John},
  journal={Nature Physics},
  volume={16},
  number={10},
  pages={1050--1057},
  year={2020},
  publisher={Nature Publishing Group UK London}
}

@article{braunstein1994statistical,
  title={Statistical distance and the geometry of quantum states},
  author={Braunstein, Samuel L and Caves, Carlton M},
  journal={Physical Review Letters},
  volume={72},
  number={22},
  pages={3439},
  year={1994},
  publisher={APS}
}

@article{petz1996geometries,
  title={Geometries of quantum states},
  author={Petz, D{\'e}nes and Sud{\'a}r, Csaba},
  journal={Journal of Mathematical Physics},
  volume={37},
  number={6},
  pages={2662--2673},
  year={1996},
  publisher={American Institute of Physics}
}

@article{cerezo2021variational,
  title={Variational quantum algorithms},
  author={Cerezo, Marco and Arrasmith, Andrew and Babbush, Ryan and Benjamin, Simon C and Endo, Suguru and Fujii, Keisuke and McClean, Jarrod R and Mitarai, Kosuke and Yuan, Xiao and Cincio, Lukasz and others},
  journal={Nature Reviews Physics},
  volume={3},
  number={9},
  pages={625--644},
  year={2021},
  publisher={Nature Publishing Group UK London}
}

@article{kolotouros2024random,
  title={Random natural gradient},
  author={Kolotouros, Ioannis and Wallden, Petros},
  journal={Quantum},
  volume={8},
  pages={1503},
  year={2024},
  publisher={Verein zur F{\"o}rderung des Open Access Publizierens in den Quantenwissenschaften}
}

@article{bottou2018optimization,
  author  = {Bottou, L{\'e}on and Curtis, Frank E and Nocedal, Jorge},
  title   = {Optimization methods for large-scale machine learning},
  journal = {SIAM Review},
  volume  = {60},
  number  = {2},
  pages   = {223--311},
  year    = {2018},
}

@article{ghadimi2013stochastic,
  title={Stochastic first-and zeroth-order methods for nonconvex stochastic programming},
  author={Ghadimi, Saeed and Lan, Guanghui},
  journal={SIAM journal on optimization},
  volume={23},
  number={4},
  pages={2341--2368},
  year={2013},
  publisher={SIAM}
}

@article{gacon2021simultaneous,
  title={Simultaneous perturbation stochastic approximation of the quantum fisher information},
  author={Gacon, Julien and Zoufal, Christa and Carleo, Giuseppe and Woerner, Stefan},
  journal={Quantum},
  volume={5},
  pages={567},
  year={2021},
  publisher={Verein zur F{\"o}rderung des Open Access Publizierens in den Quantenwissenschaften}
}

@article{koczor2022quantum,
  title={Quantum natural gradient generalized to noisy and nonunitary circuits},
  author={Koczor, B{\'a}lint and Benjamin, Simon C},
  journal={Physical Review A},
  volume={106},
  number={6},
  pages={062416},
  year={2022},
  publisher={APS}
}

@article{van2021measurement,
  title={Measurement cost of metric-aware variational quantum algorithms},
  author={van Straaten, Barnaby and Koczor, B{\'a}lint},
  journal={PRX Quantum},
  volume={2},
  number={3},
  pages={030324},
  year={2021},
  publisher={APS}
}

@article{shi2026weighted,
  title={Weighted approximate quantum natural gradient for variational quantum eigensolver},
  author={Shi, Chenyu and Dunjko, Vedran and Wang, Hao},
  journal={Quantum Science and Technology},
  volume={11},
  number={1},
  pages={015060},
  year={2026},
  publisher={IOP Publishing}
}

@article{van2023probabilistic,
  title={Probabilistic error cancellation with sparse Pauli--Lindblad models on noisy quantum processors},
  author={Van Den Berg, Ewout and Minev, Zlatko K and Kandala, Abhinav and Temme, Kristan},
  journal={Nature physics},
  volume={19},
  number={8},
  pages={1116--1121},
  year={2023},
  publisher={Nature Publishing Group UK London}
}

@article{naved2026robust,
  title={Robust integrated learning and Pauli noise mitigation for parametrized quantum circuits},
  author={Naved, Md Mobasshir Arshed and Xie, Wenbo and Szpankowski, Wojciech and Grama, Ananth},
  journal={Advances in Neural Information Processing Systems},
  volume={38},
  pages={14224--14270},
  year={2026}
}

@article{amari1998natural,
  title={Natural gradient works efficiently in learning},
  author={Amari, Shun-Ichi},
  journal={Neural computation},
  volume={10},
  number={2},
  pages={251--276},
  year={1998},
  publisher={MIT Press}
}

@article{plodzien2026operator,
  title={Operator spreading and recoverability of local quantum Fisher information in a $ U (1) $-broken spin chain},
  author={P{\l}odzie{\'n}, Marcin and Chwede{\'n}czuk, Jan},
  journal={arXiv preprint arXiv:2605.02774},
  year={2026}
}

@article{bharti2022noisy,
  title={Noisy intermediate-scale quantum algorithms},
  author={Bharti, Kishor and Cervera-Lierta, Alba and Kyaw, Thi Ha and Haug, Tobias and Alperin-Lea, Sumner and Anand, Abhinav and Degroote, Matthias and Heimonen, Hermanni and Kottmann, Jakob S and Menke, Tim and others},
  journal={Reviews of Modern Physics},
  volume={94},
  number={1},
  pages={015004},
  year={2022},
  publisher={APS}
}

@article{hoeffding1963probability,
  title={Probability inequalities for sums of bounded random variables},
  author={Hoeffding, Wassily},
  journal={Journal of the American statistical association},
  volume={58},
  number={301},
  pages={13--30},
  year={1963},
  publisher={Taylor \& Francis}
}

@article{javadi2024quantum,
  title={Quantum computing with Qiskit},
  author={Javadi-Abhari, Ali and Treinish, Matthew and Krsulich, Kevin and Wood, Christopher J and Lishman, Jake and Gacon, Julien and Martiel, Simon and Nation, Paul D and Bishop, Lev S and Cross, Andrew W and others},
  journal={arXiv preprint arXiv:2405.08810},
  year={2024}
}

@article{petz1996monotone,
  title={Monotone metrics on matrix spaces},
  author={Petz, D{\'e}nes},
  journal={Linear algebra and its applications},
  volume={244},
  pages={81--96},
  year={1996},
  publisher={Elsevier}
}

@article{gessner2020multiparameter,
  title={Multiparameter squeezing for optimal quantum enhancements in sensor networks},
  author={Gessner, Manuel and Smerzi, Augusto and Pezz{\`e}, Luca},
  journal={Nature communications},
  volume={11},
  number={1},
  pages={3817},
  year={2020},
  publisher={Nature Publishing Group UK London}
}
\bibliographystyle{iclr2027_conference}

% =============================================================================
% APPENDIX
% =============================================================================

\appendix
\newpage
\crefname{appendix}{Appendix}{Appendices}
\Crefname{appendix}{Appendix}{Appendices}
\crefalias{section}{appendix}
\crefalias{subsection}{appendix}
\crefalias{subsubsection}{appendix}

\section{SLD superoperator details}
\label{app:sld}

\subsection{Rank-deficient SLD support condition}
\label{app:sld-details}
Let
\begin{align*}
    \rho = \sum_m p_m\outer{m}{m}.
\end{align*}
In the eigenbasis of $\rho$,
\begin{align}
    \cR_\rho(\outer{m}{m'}) &= \frac12\left( \rho\outer{m}{m'}+\outer{m}{m'}\rho \right)\nonumber\\
    &= \frac12\left( p_m\outer{m}{m'}+p_{m'}\outer{m}{m'} \right)\nonumber\\
    &= \frac{p_m+p_{m'}}{2}\outer{m}{m'}.
    \label{eq:Rrho-eigenbasis}
\end{align}
Therefore the Moore--Penrose pseudoinverse acts as
\begin{align}
    \cR_\rho^+(\outer{m}{m'}) =
    \begin{cases}
        \displaystyle \frac{2}{p_m+p_{m'}}\outer{m}{m'}, & p_m+p_{m'}>0,
        \\[2mm] 0, & p_m=p_{m'}=0.
    \end{cases}
    \label{eq:Rrho-pinv}
\end{align}
Hence
\begin{align*}
    \Ker(\cR_\rho) = \operatorname{span} \left\{ \outer{m}{m'}:p_m=p_{m'}=0 \right\}.
\end{align*}

Let $\Pi_0$ be the projector onto $\Ker(\rho)$. From \cref{eq:Rrho-eigenbasis}, components supported entirely in $\Ker(\rho)$ cannot be produced by $\cR_\rho$. So a Hermitian operator $T$ belongs to $\Ran(\cR_\rho)$ exactly when
\begin{align}
    \Pi_0T\Pi_0=0.
    \label{eq:kernel-support-condition}
\end{align}
For such $T$,
\begin{align*}
    \cR_\rho\cR_\rho^+(T)=T.
\end{align*}
The Hermitian solutions $L=L^\dagger$ of $\cR_\rho(L)=T$ are
\begin{align*}
    L = \cR_\rho^+(T)+K, \qquad K=K^\dagger, \quad \cR_\rho(K)=0.
\end{align*}
The pseudoinverse selects the minimum-Hilbert--Schmidt-norm representative. For full-rank $\rho$, $\Ker(\rho)=\CurB{0}$, so every Hermitian $T$ lies in $\Ran(\cR_\rho)$.

\subsection{Equivalence of SLD-QFIM formulas}
\label{sld_derivation}

Using the SLD equation in \cref{eq:sld-equation},
\begin{align*}
    \trace{T_jS_\ell} &= \frac12 \trace{(\rho S_j+S_j\rho)S_\ell}\\
    &= \frac12\trace{\rho S_jS_\ell} + \frac12\trace{S_j\rho S_\ell} \\
    &= \frac12\trace{\rho S_jS_\ell} + \frac12\trace{\rho S_\ell S_j} \\
    &= \frac12\trace{\rho\{S_j,S_\ell\}},
\end{align*}
where the third equality uses cyclicity of trace. Therefore
\begin{align*}
    F^{\rm SLD}_{j\ell} = \trace{T_jS_\ell}
    = \trace{T_j\cR_\rho^+(T_\ell)}.
\end{align*}

Using the eigenbasis representation of $\cR_\rho^+$ in
\cref{eq:Rrho-pinv},
\begin{align*}
    \langle m|\cR_\rho^+(T_\ell)|m'\rangle =
    \begin{cases}
        \frac{2\langle m|T_\ell|m'\rangle}{p_m+p_{m'}},
        & p_m+p_{m'}>0,\\[2mm]
        0,
        & p_m=p_{m'}=0.
    \end{cases}
\end{align*}
Substituting this into $F^{\rm SLD}_{j\ell}=\trace{T_j\cR_\rho^+(T_\ell)}$ gives
\begin{align*}
    F^{\rm SLD}_{j\ell} &= \sum_{m,m'} \langle m|T_j|m'\rangle
    \langle m'|\cR_\rho^+(T_\ell)|m\rangle \\
    &= 2 \sum_{\substack{m,m'\\ p_m+p_{m'}>0}} \frac{\langle m|T_j|m'\rangle \langle m'|T_\ell|m\rangle }{p_m+p_{m'}}.
\end{align*}

\subsection{Proof of the SLD variational principle}
\label{app:sld-var-proof}

\begin{proof}
Since $S(v)=\cR_\rho^+(T(v))$ and $T(v)\in\Ran(\cR_\rho)$,
\begin{align*}
    T(v) = \cR_\rho(S(v)).
\end{align*}
By \cref{eq:Rrho-eigenbasis}, $\cR_\rho$ is self-adjoint with respect to the Hilbert--Schmidt inner product. Therefore,
\begin{align*}
    \trace{T(v)L} &= \trace{\cR_\rho(S(v))L} \\
    &= \trace{S(v)\cR_\rho(L)} \\
    &= \langle S(v),L\rangle_\rho .
\end{align*}
For Hermitian $L$,
\begin{align*}
    \norm{L}_\rho^2 &= \trace{L\cR_\rho(L)} \\
    &= \trace{\rho L^2}.
\end{align*}
Hence
\begin{align}
    2\trace{T(v)L} - \trace{\rho L^2} &= 2\langle S(v),L\rangle_\rho - \norm{L}_\rho^2 \nonumber \\
    &= \norm{S(v)}_\rho^2 - \left( \norm{L}_\rho^2 -2\langle S(v),L\rangle_\rho +\norm{S(v)}_\rho^2
    \right) \nonumber \\
    &= \norm{S(v)}_\rho^2 - \norm{L-S(v)}_\rho^2.
    \label{eq:sld-complete-square}
\end{align}
The eigenvalues of $\cR_\rho$ in \cref{eq:Rrho-eigenbasis} are nonnegative, so $\cR_\rho$ is positive semidefinite. Hence
\begin{align*}
    \norm{L-S(v)}_\rho^2=0 \quad\Longleftrightarrow\quad L-S(v)\in\Ker(\cR_\rho).
\end{align*}
By \cref{eq:sld-complete-square}, the objective is maximized exactly when $L-S(v)\in\Ker(\cR_\rho)$. Therefore the maximizers are
\begin{align*}
    L = S(v)+K, \qquad K=K^\dagger, \quad \cR_\rho(K)=0.
\end{align*}
The maximum value is given by,
\begin{align*}
    \max_{L=L^\dagger} \CurB{ 2\trace{T(v)L}-\trace{\rho L^2}} = \norm{S(v)}_\rho^2 = v^\top F^{\rm SLD}v.
\end{align*}
\end{proof}

\section{Proofs and auxiliary results for local reduced-state SLD geometry}
\label{app:local-sld-proofs}

\subsection{Reduced-state support compatibility}

\begin{lemma}[Reduced-state support compatibility]
\label{lem:reduced-support}
Let $T=T^\dagger\in\Ran(\cR_\rho)$ and, for a subsystem $w$, define
\begin{align*}
    \rho_{w} &= \ptrace{w^{c}}{\rho}, & T_{w} &= \ptrace{w^{c}}{T}.
\end{align*}
Then
\begin{align*}
    T_{w} \in \Ran(\cR_{\rho_{w}}).
\end{align*}
\end{lemma}

\begin{proof}
Since $T\in\Ran(\cR_\rho)$, there exists a Hermitian operator $S$ such that
\begin{align*}
    T = \cR_\rho(S) = \frac12(\rho S+S\rho).
\end{align*}
Let $P_{w}$ be the projector onto $\Ker(\rho_{w})$ and define
\begin{align*}
    Q_w= P_w\otimes I_{w^c}.
\end{align*}
By the property of partial trace,
\begin{align*}
    \trace{Q_w\rho}= \trace{(P_w\otimes I_{w^c})\rho} =\trace{P_w\rho_w} = 0,
\end{align*}
where the last equality follows because $P_w$ projects onto $\Ker(\rho_w)$. Since $\rho\succeq0$ and $Q_w$ is a projector, we get
\begin{align*}
    \trace{Q_w\rho} = \trace{\rho^{1/2}Q_w\rho^{1/2}} = 
    \trace{\left(Q_w\rho^{1/2}\right)^\dagger
    \left(Q_w\rho^{1/2}\right)}= 0.
\end{align*}
Hence $Q_w\rho^{1/2}=0$ and therefore $Q_w\rho=\rho Q_w=0$.

Using the expression for $T$,
\begin{align*}
    Q_wTQ_w &= \frac12 \left( Q_w\rho SQ_w + Q_wS\rho Q_w \right) = 0.
\end{align*}
Taking the partial trace over $w^c$ gives
\begin{align*}
    \ptrace{w^c}{Q_wTQ_w} = P_wT_wP_w = 0.
\end{align*}
By \cref{eq:kernel-support-condition}, $P_wT_wP_w=0$ implies
\begin{align*}
    T_w\in\Ran(\cR_{\rho_w}).
\end{align*}
\end{proof}

\subsection{Proof of \cref{thm:local-hierarchy}}
\label{app:local-hierarchy-proof}

\begin{proof}
For a parameter direction $v$, write $T_q^{(r)}(v)=\sum_jv_jT_{j,q}^{(r)}$. By definition of the reduced state and reduced tangents,
\begin{align*}
    \rho_q^{(r)} &= \ptrace{w_r^c(q)}{\rho}, & T_q^{(r)}(v) &= \ptrace{w_r^c(q)}{T(v)}.
\end{align*}

Let $L_r=L_r^\dagger$ be a Hermitian operator acting on $w_r(q)$. The partial-trace identities give
\begin{align*}
    \trace{ T_q^{(r)}(v)L_r } &= \trace{ T(v) \left( L_r\otimes I_{w_r^c(q)} \right) }, \\
    \trace{ \rho_q^{(r)}L_r^2 } &= \trace{ \rho \left( L_r^2\otimes I_{w_r^c(q)} \right)}.
\end{align*}
The reduced problem can therefore be written as an optimization over embedded local Hermitian operators:
\begin{align}
    v^\top F_q^{(r)}v = \max_{L\in\cA_{q,r}} \left\{ 2\trace{T(v)L} - \trace{\rho L^2} \right\}.
    \label{eq:local-global-var}
\end{align}
The operator spaces satisfy
\begin{align*}
    \cA_{q,r} \subseteq \cA_{q,r+1} \subseteq \cA_{\rm global}.
\end{align*}
Each space contains $L=0$, so the corresponding maximum is nonnegative. As the spaces grow with $r$, the maximum cannot decrease and remains bounded by the global SLD maximum. So, for every parameter direction $v$,
\begin{align*}
    0 \le v^\top F_q^{(r)}v \le v^\top F_q^{(r+1)}v \le v^\top F^{\rm SLD}v.
\end{align*}
Hence
\begin{align*}
    0 \preceq F_q^{(r)} \preceq F_q^{(r+1)} \preceq F^{\rm SLD}.
\end{align*}
\end{proof}

\subsection{Proof of \cref{thm:localization-residual}}
\label{app:localization-residual-proof}

\begin{proof}
By \cref{eq:local-global-var},
\begin{align*}
    v^\top F_q^{(r)}v = \max_{L\in\cA_{q,r}} \CurB{ 2\trace{T(v)L}-\trace{\rho L^2}}.
\end{align*}
Using \cref{eq:sld-complete-square},
\begin{align*}
    v^\top F_q^{(r)}v &= \max_{L\in\cA_{q,r}} \CurB{ \norm{S(v)}_\rho^2 - \norm{S(v)-L}_\rho^2 }\\
    &= \norm{S(v)}_\rho^2 - \min_{L\in\cA_{q,r}} \norm{S(v)-L}_\rho^2.
\end{align*}
Since
\begin{align*}
    v^\top F^{\rm SLD}v=\norm{S(v)}_\rho^2,
\end{align*}
we obtain
\begin{align*}
    v^\top \left( F^{\rm SLD}-F_q^{(r)} \right)v = \min_{L\in\cA_{q,r}} \norm{S(v)-L}_\rho^2.
\end{align*}
\end{proof}

\subsection{Range compatibility}
\label{app:range-compat-proof}

Optimizing the score coefficients in the proof of \cref{thm:restricted-local} gives the stationarity equation $Ac=B^\top v$. Since $A$ may be singular, this equation has a solution only if $B^\top v\in\Ran(A)$. The next lemma shows that this holds for every parameter direction $v$.

\begin{lemma}[Range compatibility]
\label{lem:range-compat}
For the matrices $A$ and $B$ defined in \cref{eq:AB-local}, 
\begin{align*}
    \Ran(B^\top) \subseteq \Ran(A).
\end{align*}
Equivalently, $B^\top v\in\Ran(A)$ for every parameter direction $v$.
\end{lemma}

\begin{proof}
Let $c=(c_1,\ldots,c_{m_w})^\top\in\bbR^{m_w}$ satisfy $Ac=0$, and define
\begin{align*}
    L' = \sum_{a=1}^{m_w} c_a\overline P_a.
\end{align*}
Using the definition of $L'$ and \cref{eq:AB-local},
\begin{align*}
    \norm{L'}_{\rho_w}^2 &=
    \frac12\trace{\rho_w\CurB{L',L'}}\\
    &= \frac12 \sum_{a,a'} c_a c_{a'} \trace{\rho_w \CurB{\overline P_a,\overline P_{a'}}} \\
    &=\sum_{a,a'} c_a A_{aa'} c_{a'}\\
    &= c^\top A c = 0.
\end{align*}
By \cref{lem:reduced-support}, each reduced tangent $T_{j,w}$ admits a local SLD operator $S_{j,w}$ satisfying
\begin{align*}
    T_{j,w} = \cR_{\rho_{w}}(S_{j,w}).
\end{align*}
Now,
\begin{align*}
    (Bc)_j &=\sum_a c_aB_{ja} \\ &= \trace{T_{j,w}L'} \\
    &= \langle S_{j,w},L'\rangle_{\rho_{w}}.
\end{align*}
By Cauchy--Schwarz in the $\rho_w$-weighted seminorm,
\begin{align*}
    \left|\langle S_{j,w},L'\rangle_{\rho_w}\right|^2 \le \norm{S_{j,w}}_{\rho_w}^2 \norm{L'}_{\rho_w}^2 = 0,
\end{align*}
and hence $(Bc)_j=0$ for every $j$. Thus
\begin{align*}
    \Ker(A)\subseteq\Ker(B).
\end{align*}

Taking orthogonal complements and using $A=A^\top$ gives
\begin{align*}
    \Ran(B^\top) = \Ker(B)^\perp \subseteq \Ker(A)^\perp = \Ran(A).
\end{align*}
\end{proof}

\subsection{Proof of \cref{thm:restricted-local}}
\label{app:restricted-local-proof}
This follows the response--covariance structure of moment-matrix Fisher bounds ~\citep{gessner2020multiparameter}, with singular $A$ handled using \cref{lem:range-compat}.

\begin{proof}
For a parameter direction $v$, write $T_{w}(v)=\sum_jv_jT_{j,w}$. By \cref{eq:local-score-space}, any restricted score $L'\in\cV_w$ can be written as
\begin{align*}
    L' = \sum_{a=1}^{m_w} c_a\overline P_a, \qquad c=(c_1,\ldots,c_{m_w})^\top \in \bbR^{m_w}.
\end{align*}
Using the definitions of $A$ and $B$,
\begin{align*}
    \trace{T_w(v)L'} &= \sum_{j,a}v_jc_a\trace{T_{j,w}\overline P_a} = v^\top Bc,
\end{align*}
where centering does not change the response because
$\trace{T_{j,w}}=0$. Similarly,
\begin{align*}
    \trace{\rho_w(L')^2} &= \frac12\sum_{a,a'}c_ac_{a'} \trace{\rho_w\{\overline P_a,\overline P_{a'}\}} = c^\top Ac.
\end{align*}
Therefore the restricted variational objective is
\begin{align*}
    2\trace{T_{w}(v)L'} - \trace{\rho_{w}(L')^2} = 2v^\top Bc - c^\top Ac.
\end{align*}
Since $A$ is a Gram matrix, $A=A^\top\succeq0$, so the objective is concave in $c$. Its gradient is
\begin{align*}
    \nabla_c\left(2v^\top Bc-c^\top Ac\right)= 2B^\top v-2Ac.
\end{align*}
The stationary points therefore satisfy
\begin{align*}
    Ac=B^\top v.
\end{align*}

If $A$ were invertible, this equation would give $c=A^{-1}B^\top v$. Since $A$ may be singular, we instead use the Moore--Penrose pseudoinverse. By \cref{lem:range-compat},
$B^\top v\in\Ran(A)$, so
\begin{align*}
    c^\star &= A^+B^\top v, & Ac^\star &= AA^+B^\top v = B^\top v.
\end{align*}
Thus $c^\star$ satisfies the stationarity equation. Since the objective is
concave, it is a global maximizer.

Substituting $c^\star$ into the variational objective gives
\begin{align*}
    \max_{c\in\bbR^{m_w}}\CurB{2v^\top Bc-c^\top Ac}= 2v^\top Bc^\star-(c^\star)^\top Ac^\star = v^\top BA^+B^\top v.
\end{align*}
By definition of the restricted metric,
\begin{align*}
    v^\top F_{\cV_w}v = \max_{c\in\bbR^{m_w}}\CurB{2v^\top Bc-c^\top Ac}.
\end{align*}
Therefore, for every parameter direction $v$,
\begin{align*}
    v^\top F_{\cV_w}v=v^\top BA^+B^\top v,
\end{align*}
and hence
\begin{align*}
    F_{\cV_{w}} = BA^+B^\top.
\end{align*}
Since $\cV_w$ is a subspace of the Hermitian operators on $w$, the argument in \cref{app:local-hierarchy-proof} gives, for every $v$,
\begin{align*}
    0 \le v^\top F_{\cV_w}v \le v^\top F_w^{\rm SLD}v.
\end{align*}
Therefore,
\begin{align*}
    0 \preceq F_{\cV_{w}} \preceq F_{w}^{\rm SLD}.
\end{align*}
\end{proof}

\subsection{Full Pauli score space}
\label{app:complete-pauli}

Let $\CurB{P_a}_{a=1}^{m_w}$ be the set of all nonidentity Pauli strings on $w$ with $ m_w =4^{|w|}-1$. For a parameter direction $v$, define
\begin{align*}
    S_w(v)&= \sum_jv_jS_{j,w} & T_w(v) &= \sum_jv_jT_{j,w}.
\end{align*}
By linearity of $\cR_{\rho_w}$,
\begin{align*}
    \cR_{\rho_w}(S_w(v)) &= \sum_jv_j\cR_{\rho_w}(S_{j,w})\\ 
    &= \sum_jv_jT_{j,w}\\
    &= T_w(v).
\end{align*}
So $S_w(v)$ is an SLD operator for the reduced tangent $T_w(v)$. Taking the trace of this equation gives
\begin{align*}
    \trace{\rho_wS_w(v)} = \trace{T_w(v)} = 0.
\end{align*}
Since the identity and all nonidentity Pauli strings form a basis for Hermitian operators on $w$, we can write
\begin{align*}
    S_w(v) = c_0I+\sum_{a=1}^{m_w} c_aP_a, \qquad c_0,c_a\in\bbR.
\end{align*}
Using $\trace{\rho_wS_w(v)}=0$ gives
\begin{align*}
    c_0 = -\sum_{a=1}^{m_w} c_a\trace{\rho_wP_a}.
\end{align*}
Therefore,
\begin{align*}
    S_w(v) &= \sum_{a=1}^{m_w} c_a \left( P_a-\trace{\rho_wP_a}I \right)\\ 
    &= \sum_{a=1}^{m_w} c_a\overline P_a \in\cV_w.
\end{align*}

By \cref{lem:sld-var}, $S_w(v)$ attains the exact reduced-state maximum in direction $v$. Since $S_w(v)\in\cV_w$, the same maximum is attained after restricting the score space to $\cV_w$. Hence, for every $v$,
\begin{align*}
    v^\top F_{\cV_w}v = v^\top F_w^{\rm SLD}v.
\end{align*}
Therefore,
\begin{align*}
    F_{\cV_w} = F_w^{\rm SLD}.
\end{align*}
Using $F_{\cV_w}=BA^+B^\top$ from \cref{thm:restricted-local}, we obtain
\begin{align*}
    BA^+B^\top = F_w^{\rm SLD}.
\end{align*}

\subsection{Nested score-space hierarchy}
\label{app:score-hierarchy-proof}

\begin{proposition}[Nested score-space hierarchy]
\label{prop:score-hierarchy}
For a fixed reduced state family on $w$,
\begin{align*}
    0 \preceq F_{w,1} \preceq F_{w,2} \preceq \cdots \preceq F_{w,|w|} = F_{w}^{\rm SLD}.
\end{align*}
\end{proposition}

\begin{proof}
The centered score spaces satisfy
\begin{align*}
    \cV_{w,1} \subseteq \cV_{w,2} \subseteq \cdots \subseteq \cV_{w,|w|}.
\end{align*}
The same variational-set argument used in \cref{app:local-hierarchy-proof} gives, for every parameter direction $v$,
\begin{align*}
    0 \leq v^\top F_{w,1}v \leq v^\top F_{w,2}v \leq \cdots \leq v^\top F_{w,|w|}v.
\end{align*}

For any $k_S \ge |w|$, the retained Pauli set contains all nonidentity Pauli strings on $w$. By \cref{app:complete-pauli},
\begin{align*}
    F_{w,k_S} = F_{w,|w|} = F_{w}^{\rm SLD}.
\end{align*}
\end{proof}

\subsection{Score-space ridge bias}
\label{app:score-ridge-proof}

For a fixed window $w$, define the score-regularized metric by
\begin{align*}
    F_{w,k_S,\gamma} = B_{k_S} \left( A_{k_S}+\gamma I \right)^{-1} B_{k_S}^{\top}, \qquad \gamma>0.
\end{align*}

\begin{proposition}[Score-space ridge bias]
\label{prop:score-ridge}
Assume $A_{k_S}$ has at least one positive eigenvalue, and let
\begin{align*}
    \lambda_{k_S}^{+} = \lambda_{\min}^+(A_{k_S})
\end{align*}
denote its smallest strictly positive eigenvalue. Then
\begin{align*}
    0 \preceq B_{k_S}A_{k_S}^+B_{k_S}^\top - F_{w,k_S,\gamma}, 
\end{align*}
and
\begin{align*}
    \norm{ B_{k_S}A_{k_S}^+B_{k_S}^\top - F_{w,k_S,\gamma}}_{\op} \le \frac{\gamma} {\lambda_{k_S}^{+}(\lambda_{k_S}^{+}+\gamma)}
    \norm{B_{k_S}}_{\op}^2.
\end{align*}
\end{proposition}

\begin{proof}
Let $\Pi_A$ denote the orthogonal projector onto $\Ran(A_{k_S})$. By \cref{lem:range-compat},
\begin{align*}
    B_{k_S} = B_{k_S}\Pi_A.
\end{align*}
Therefore
\begin{align*}
    & B_{k_S}A_{k_S}^+B_{k_S}^\top - B_{k_S} (A_{k_S}+\gamma I)^{-1} B_{k_S}^\top \nonumber\\
    &\qquad= B_{k_S}\Pi_A \left[ A_{k_S}^+ - (A_{k_S}+\gamma I)^{-1} \right] \Pi_AB_{k_S}^\top.
\end{align*}
On $\Ran(A_{k_S})$, every eigenvalue satisfies $\lambda\ge\lambda_{k_S}^{+}>0$, and
\begin{align*}
    \frac1\lambda - \frac1{\lambda+\gamma} = \frac{\gamma} {\lambda(\lambda+\gamma)} \ge 0.
\end{align*}
Hence
\begin{align*}
    0 \preceq B_{k_S}A_{k_S}^+B_{k_S}^\top - F_{w,k_S,\gamma}.
\end{align*}
Moreover,
\begin{align*}
    \norm{ \Pi_A \left[ A_{k_S}^+ - (A_{k_S}+\gamma I)^{-1} \right] \Pi_A }_{\op} \le \frac{\gamma} {\lambda_{k_S}^{+}(\lambda_{k_S}^{+}+\gamma)}.
\end{align*}

It follows that
\begin{align*}
    \norm{  B_{k_S}A_{k_S}^+B_{k_S}^\top - F_{w,k_S,\gamma} }_{\op} &\le
    \norm{B_{k_S}}_{\op}^2 \norm{ \Pi_A \left[ A_{k_S}^+-(A_{k_S}+\gamma I)^{-1} \right] \Pi_A }_{\op} \\ 
    &\le \frac{\gamma} {\lambda_{k_S}^{+}(\lambda_{k_S}^{+}+\gamma)} \norm{B_{k_S}}_{\op}^2.
\end{align*}
\end{proof}
\subsection{Block-local radius hierarchy}
\label{app:block-hierarchy-proof}

\begin{proposition}[Block-local radius hierarchy]
\label{prop:block-hierarchy}
For fixed parameter blocks,
\begin{align*}
    0 \preceq F_{\rm blk}^{(r)} \preceq F_{\rm blk}^{(r+1)} \preceq F_{\rm BD}^{\rm global}.
\end{align*}
\end{proposition}

\begin{proof}
By \cref{thm:local-hierarchy}, restricting the metric to each parameter block gives, for every $b$,
\begin{align*}
    0 \preceq \left[ F_{q_b}^{(r)} \right]_{\cB_b\cB_b} \preceq \left[ F_{q_b}^{(r+1)} \right]_{\cB_b\cB_b} \preceq \left[ F^{\rm SLD} \right]_{\cB_b\cB_b}.
\end{align*}
Taking the direct sum over $b=1,\ldots,n_B$ gives
\begin{align*}
    0 \preceq F_{\rm blk}^{(r)} \preceq F_{\rm blk}^{(r+1)} \preceq F_{\rm BD}^{\rm global}.
\end{align*}
\end{proof}

\section{Worked Example of the Local-SLD Construction}
\label{app:worked-example}

Consider a five-qubit chain with depth $d=2$. Each layer applies trainable $Y$ and $Z$ rotations on every qubit, followed by fixed nearest-neighbor CNOT gates. The CNOT gates are part of the noisy circuit but do not carry trainable parameters.

For each qubit $b$, the parameter block contains its four trainable rotation parameters from both layers:
\begin{align*}
    \cB_b = \CurB{ \theta_{Y,b,1}, \theta_{Z,b,1}, \theta_{Y,b,2}, \theta_{Z,b,2}}, \qquad |\cB_b|=4.
\end{align*}
There are five parameter blocks and $p=20$ trainable parameters. The block-local preconditioner retains parameter couplings within each block and discards couplings between different blocks.

For radius $r$, let $w_b=w_r(b)$ denote the physical window associated with block $\cB_b$. Now, consider the central block $\cB_3$. With radius $r=1$, its associated physical window is
\begin{align*}
    w_3=w_1(3)=\CurB{2,3,4}.
\end{align*}
The corresponding reduced state and tangent operators are
\begin{align}
    \rho_{w_3} &= \ptrace{\CurB{1,5}}{\rho}, &
    T_{j,w_3} &= \ptrace{\CurB{1,5}}{T_j}, \qquad j\in\cB_3.
    \label{eq:worked-reduced-state}
\end{align}

The four operators $T_{j,w_3}$ describe how the same three-qubit reduced state changes under the four parameters in $\cB_3$. The effects of the fixed entangling gates and circuit noise are already included in $\rho$ and $T_j$. Although entangling gates can spread the effect of a parameter beyond its original qubit, the reduction in \cref{eq:worked-reduced-state} retains only the part visible on $w_3$.

For the three-qubit window $w_3$, let
\begin{align*}
    \cS_{w_3,k_S} &= \CurB{ P: \supp(P)\subseteq w_3, 1\le\wt(P)\le k_S },\\
    \cV_{w_3,k_S} &=\operatorname{span}_{\bbR} \CurB{ \overline P: P \in\cS_{w_3,k_S} }, \qquad \overline P=P-\trace{\rho_{w_3}P}I.
\end{align*}
The number of retained Pauli score operators is
\begin{align*}
    |\cS_{w_3,k_S}| = \sum_{s=1}^{\min\CurB{k_S,3}}\binom{3}{s}3^s.
\end{align*}
Hence
\begin{align*}
    |\cS_{w_3,1}|=9,\qquad |\cS_{w_3,2}|=36,\qquad |\cS_{w_3,3}|=63.
\end{align*}
Here, $k_S=1$ retains the weight-one Pauli strings, while $k_S=2$ retains all Pauli strings of weights one and two. At $k_S=3$, all $4^3-1=63$ nonidentity Pauli strings on $w_3$ are retained, giving the full local score space.

Define the retained Pauli strings by $\CurB{P_a}_{a=1}^{|\cS_{w_3,k_S}|}$, with
\begin{align*}
    \overline P_a=P_a-\trace{\rho_{w_3}P_a}I.
\end{align*}
To construct the metric block for $\cB_3$, we use only the response rows associated with its four parameters. The score-Gram and response matrices are
\begin{align*}
    (A_{3,k_S})_{aa'} &= \frac12 \trace{ \rho_{w_3} \CurB{\overline P_a,\overline P_{a'}}},
    \\
    (B_{3,k_S})_{ja} &= \trace{T_{j,w_3}\overline P_a} = \trace{T_{j,w_3}P_a}, \qquad j\in\cB_3.
\end{align*}
For the choice $k_S=3$,
\begin{align*}
    A_{3,3} &\in \bbR^{63\times63}, & B_{3,3} &\in \bbR^{4\times63}.
\end{align*}

Although $A_3$ has $63^2$ entries, these entries are not measured independently. They are reconstructed from local Pauli moments, as discussed in \cref{app:finite-shot-details}.

The unregularized metric block is
\begin{align*}
    F_{3,k_S} = B_{3,k_S}A_{3,k_S}^{+}B_{3,k_S}^{\top}.
\end{align*}
Let $F_3^{(1)}$ denote the exact reduced-state SLD-QFIM on $w_1(3)$. At $k_S=3$, the score space is complete, so
\begin{align*}
    F_{3,3} = B_{3,3}A_{3,3}^{+}B_{3,3}^{\top} = \left[ F_3^{(1)}\right]_{\cB_3\cB_3}.
\end{align*}

The regularized construction replaces the pseudoinverse by a ridge solve:
\begin{align*}
    F_{3,k_S,\gamma} = B_{3,k_S} \left(A_{3,k_S}+\gamma I\right)^{-1} B_{3,k_S}^{\top},
    \qquad \gamma>0.
\end{align*}

The final $4\times4$ matrix is generally dense. Writing the parameters in the order
\begin{align*}
    \left( \theta_{Y,3,1}, \theta_{Z,3,1}, \theta_{Y,3,2}, \theta_{Z,3,2} \right),
\end{align*}
we can write
\begin{align*}
    F_{3,k_S,\gamma} =
    \begin{pmatrix}
        f_{11} & f_{12} & f_{13} & f_{14}\\
        f_{21} & f_{22} & f_{23} & f_{24}\\
        f_{31} & f_{32} & f_{33} & f_{34}\\
        f_{41} & f_{42} & f_{43} & f_{44}
    \end{pmatrix},
\end{align*}
where $f_{ij}=f_{ji}$. Thus couplings between different parameters in $\cB_3$, such as the coupling between $\theta_{Y,3,1}$ and $\theta_{Z,3,2}$, are retained. The block approximation does not diagonalize the parameters within $\cB_3$.

\paragraph{Effect of $k_S$.}
Keeping the same physical window $w_3=\CurB{2,3,4}$ but choosing $k_S=2$ gives
\begin{align*}
    A_{3,2} &\in \bbR^{36\times36}, & B_{3,2} &\in \bbR^{4\times36}.
\end{align*}
The unregularized restricted metrics satisfy
\begin{align*}
    0 \preceq F_{3,1} \preceq F_{3,2} \preceq F_{3,3} = \left[F_3^{(1)}\right]_{\cB_3\cB_3}.
\end{align*}
Thus $r$ and $k_S$ control different approximations. The radius $r$ determines which physical qubits are retained, while $k_S$ determines which Pauli weights are retained within that window.

\paragraph{Assembly of the block metric.}
For each block, write
\begin{align*}
    F_{b,k_S,\gamma} =\left[F_{w_b,k_S,\gamma}\right]_{\cB_b\cB_b}.
\end{align*}
The full block-local metric is then
\begin{align*}
    F_{\rm blk}^{(r,k_S,\gamma)} = \bigoplus_{b=1}^{5} F_{b,k_S,\gamma}.
\end{align*}
For the open five-qubit chain with $r=1$, the five windows are
\begin{align*}
    w_1&=\CurB{1,2}, & w_2&=\CurB{1,2,3}, & w_3&=\CurB{2,3,4}, & w_4&=\CurB{3,4,5},& w_5&=\CurB{4,5}.
\end{align*}
The interior windows contain three qubits and have $4^3-1=63$ complete nonidentity Pauli scores. The two boundary windows contain two qubits and have $4^2-1=15$. Since a Pauli string on $w_b$ cannot have weight greater than $|w_b|$, the nominal cutoff $k_S=3$ is automatically complete on the boundary windows.

Writing $F_b=F_{b,k_S,\gamma}$ for brevity, the preconditioner has the form
\begin{align*}
    F_{\rm blk}^{(r,k_S,\gamma)}=
    \begin{pmatrix}
        F_1 & 0 & 0 & 0 & 0\\
        0 & F_2 & 0 & 0 & 0\\
        0 & 0 & F_3 & 0 & 0\\
        0 & 0 & 0 & F_4 & 0\\
        0 & 0 & 0 & 0 & F_5
    \end{pmatrix}.
\end{align*}
Each $F_b$ is dense within its parameter block, while couplings between different blocks are discarded. For example, the coupling between $\theta_{Y,3,1}$ and $\theta_{Z,3,2}$ is retained because both parameters belong to $\cB_3$. Here $w_3\cap w_4=\CurB{3,4}$. Even though these windows overlap, the coupling between $\theta_{Y,3,1}\in\cB_3$ and $\theta_{Z,4,2}\in\cB_4$ is set to zero because the parameters belong to different blocks. Increasing $r$ retains more SLD geometry within each block but does not restore couplings between blocks.

Finally, the block-local metric is used to precondition the noisy-objective gradient:
\begin{align*}
    u_{\rm blk} &= \left( F_{\rm blk}^{(r,k_S,\gamma)} +\mu I \right)^{-1}g_\eta, \qquad \mu>0.
\end{align*}
Because the metric is block diagonal, the solve can equivalently be performed independently within each parameter block $\cB_b$.

\section{Block-Local SLD-QNG Algorithm}
\label{app:algorithm}

\Cref{alg:block-local-sld} summarizes the finite-shot optimization
procedure, including metric refreshes and reuse between refresh iterations.

\begin{algorithm}[ht]
\caption{Block-local SLD QNG}
\label{alg:block-local-sld}
\begin{algorithmic}[1]
\REQUIRE Noisy circuit $\cE_\eta(\vtheta)$, noisy objective $C_\eta$, initial parameters $\vtheta^0$, parameter blocks $\CurB{\cB_b}_{b=1}^{n_B}$, anchor qubits $\CurB{q_b}_{b=1}^{n_B}$, radius $r$, score cutoff $k_S$, score-space  ridge $\gamma$, parameter ridge $\mu$, step size $\alpha$, refresh period $R_{\rm ref}$, iteration limit $t_{\max}$
\STATE Set $w_b=w_r(q_b)$ for every $b$
\FOR{$t=0,\ldots,t_{\max}-1$}
\STATE Estimate the finite-shot gradient $\widehat g_\eta^t$
\IF{$t=0$ or $t\bmod R_{\rm ref}=0$}
\FOR{$b=1,\ldots,n_B$}
\STATE Estimate $\widehat A_{b,k_S}^t$ and $\widehat B_{b,k_S}^t$, and construct $\widehat F_{b,k_S,\gamma}^t$ using \cref{eq:finite-shot-local-metric}
\ENDFOR
\STATE Assemble $\widehat F_{\rm blk}^t=\bigoplus_b\widehat F_{b,k_S,\gamma}^t$
\ELSE
\STATE Reuse $\widehat F_{\rm blk}^t=\widehat F_{\rm blk}^{t-1}$
\ENDIF
\STATE Solve $(\widehat F_{\rm blk}^t+\mu I)\widehat u_{\rm blk}^t=\widehat g_\eta^t$
\STATE Update $\vtheta^{t+1}=\vtheta^t-\alpha\widehat u_{\rm blk}^t$
\ENDFOR
\end{algorithmic}
\end{algorithm}

\section{Finite-Shot Estimation}
\label{app:finite-shot-details}

\subsection{Local score-Gram and response estimators}

For block $\cB_b$, let $w_b=w_r(q_b)$ and we write the retained Pauli set as
\begin{align*}
    \cS_{w_b,k_S} = \CurB{P_a}_{a=1}^{m_b}, \qquad m_b = |\cS_{w_b,k_S}|, \qquad p_b = |\cB_b|.
\end{align*}
For each retained Pauli string $P_a$, let
\begin{align*}
    \nu_a = \trace{\rho_{w_b}P_a}, \qquad \overline P_a = P_a-\nu_aI.
\end{align*}
The score-Gram and response matrices for block $\cB_b$ are given by
\begin{align*}
    \left(A_{b,k_S}\right)_{aa'} &= \frac12 \trace{ \rho_{w_b} \CurB{\overline P_a,\overline P_{a'}}}, \quad a,a'=1,\ldots,m_b, \\
    \left(B_{b,k_S}\right)_{ja} &= \trace{T_{j,w_b}P_a}, \quad j\in\cB_b, \quad a=1,\ldots,m_b.
\end{align*}
Let
\begin{align*}
    G_{aa'} = \frac12 \trace{ \rho_{w_b} \CurB{P_a,P_{a'}}}
\end{align*}
denote the uncentered Pauli moment. Substituting $\overline P_a=P_a-\nu_aI$ into the definition of $A_{b,k_S}$ gives
\begin{align}
    \left(A_{b,k_S}\right)_{aa'} &= \frac12 \trace{ \rho_{w_b} \CurB{ P_a-\nu_aI, P_{a'}-\nu_{a'}I } } \nonumber\\
    &= G_{aa'} - \nu_{a'}\trace{\rho_{w_b}P_a} - \nu_a\trace{\rho_{w_b}P_{a'}} + \nu_a\nu_{a'}\trace{\rho_{w_b}} \nonumber \\ 
    &= G_{aa'}-\nu_a\nu_{a'}.
    \label{eq:A-pauli-decomp}
\end{align}

The value of $G_{aa'}$ depends on whether $P_a$ and $P_{a'}$ commute:
\begin{align*}
    G_{aa'} =
    \begin{cases}
        0, & \CurB{P_a,P_{a'}} =0, \\[1mm]
        \trace{\rho_{w_b}P_aP_{a'}}, & \commutator{P_a}{P_{a'}}=0.
    \end{cases}
\end{align*}

We split the measurements taken at $\vtheta$ into two independent halves and set
\begin{align}
    \left(\widehat A_{b,k_S}\right)_{aa'} = \widehat G_{aa'} - \frac12 \left( \widehat\nu_a^{(1)} \widehat\nu_{a'}^{(2)} + \widehat\nu_a^{(2)} \widehat\nu_{a'}^{(1)} \right).
    \label{eq:A-crossfit}
\end{align}
Here $\widehat\nu_a^{(1)}$ and $\widehat\nu_a^{(2)}$ are obtained from the two halves, while $\widehat G_{aa'}$ is estimated from the full measurement pool. We use the same estimate for $\widehat G_{aa'}$ and $\widehat G_{a'a}$, so $\widehat A_{b,k_S}$ is symmetric by construction.

Since partial trace commutes with differentiation,
\begin{align*}
    T_{j,w_b} = \partial_{\theta_j}\rho_{w_b}.
\end{align*}

For the noisy circuit with parameter-independent noise, the response entries are obtained by parameter shift
\begin{align}
    \left(B_{b,k_S}\right)_{ja} &= \partial_{\theta_j} \trace{\rho_{w_b}P_a} \nonumber \\
    &= \nu_{ja}^{+}-\nu_{ja}^{-}, \qquad j\in\cB_b,
    \label{eq:B-parameter-shift}
\end{align}
where $\nu_{ja}^{\pm}$ is the expectation of $P_a$ after shifting $\theta_j$ by $\pm\pi/4$, with all other parameters fixed. Replacing these expectations by their finite-shot estimates $\widehat\nu_{ja}^{\pm}$ gives
\begin{align}
    \left(\widehat B_{b,k_S}\right)_{ja} = \widehat\nu_{ja}^{+}-\widehat\nu_{ja}^{-}.
    \label{eq:B-finite-shot}
\end{align}

\subsection{Concentration of the score-Gram and response estimators}

We now bound the error in the score-Gram estimator. Each Pauli expectation is estimated using all compatible measurement outcomes. Let $s_{A,b}$ be the minimum sample count among the Pauli expectations used to construct $\widehat A_{b,k_S}$. For cross-fitting, the samples are split equally between two disjoint subsets.

For anticommuting Pauli pairs, $G_{aa'}=0$, so only commuting pairs contribute to $G_{aa'}$. Let $\cQ_b$ denote the set of distinct nonidentity Pauli observables whose expectations are needed for these terms. Since they are supported on $w_b$, $|\cQ_b|\le 4^{|w_b|}-1$. Including the two cross-fit estimates of each $\nu_a$, the total number of expectation estimates used in the concentration bound is
\begin{align}
    K_{A,b} = |\cQ_b|+2m_b.
    \label{eq:KA-def}
\end{align}

\begin{lemma}[Score-Gram concentration]
\label{lem:A-concentration}
With probability at least $1-\delta_{A,b}$, the score-Gram estimation error
satisfies
\begin{align*}
    \epsilon_{A,b} &= \norm{ \widehat A_{b,k_S}-A_{b,k_S} }_{\op} \\
    &\le (4+\sqrt{2})m_b \sqrt{ \frac{ \log\left(2K_{A,b}/\delta_{A,b}\right)}{s_{A,b}} }.
\end{align*}
\end{lemma}

\begin{proof}
Each of the $K_{A,b}$ estimates in \cref{eq:KA-def} is a sample mean of independent measurement outcomes in $[-1,1]$. If $\overline Z_s=s^{-1}\sum_{i=1}^s Z_i$ denotes such a sample mean, then for every $t>0$ Hoeffding's inequality ~\citep{hoeffding1963probability} gives
\begin{align*}
    \Pr\left( \left|\overline Z_s-\EXP{\overline Z_s}\right|\ge t\right)\le 2\exp\left(-\frac{st^2}{2}\right).
\end{align*}

To apply a union bound over the $K_{A,b}$ estimates, we bound the failure probability of each estimate by $\delta_{A,b}/K_{A,b}$. Since $\widehat G_{aa'}$ uses at least $s_{A,b}$ samples and each cross-fit estimate uses at least $s_{A,b}/2$ samples, we choose $t_{0,b}$ and $t_{1,b}$ so that
\begin{align*}
    2\exp\left( -\frac{s_{A,b}t_{0,b}^{2}}{2} \right) &=\frac{\delta_{A,b}}{K_{A,b}},
    & 2\exp\left( -\frac{s_{A,b}t_{1,b}^{2}}{4}\right) &= \frac{\delta_{A,b}}{K_{A,b}}.
\end{align*}
By solving we get
\begin{align*}
    t_{0,b} &= \sqrt{\frac{2\log\left(2K_{A,b}/\delta_{A,b}\right)}{s_{A,b}}},
    &
    t_{1,b}&= 2 \sqrt{ \frac{ \log\left(2K_{A,b}/\delta_{A,b}\right)}{s_{A,b}}}.
\end{align*}
A union bound over the $K_{A,b}$ estimates then shows that, with probability at least $1-\delta_{A,b}$, all of these estimates satisfy
\begin{align*}
    |\widehat G_{aa'}-G_{aa'}| &\le t_{0,b}, & \left| \widehat\nu_a^{(h)}-\nu_a\right| &\le t_{1,b},
\end{align*}
where $h\in\CurB{1,2}$ labels the two cross-fit subsets.

Because Pauli expectations lie in $[-1,1]$,
\begin{align*}
    \left| \widehat\nu_a^{(1)}\widehat\nu_{a'}^{(2)}-\nu_a\nu_{a'} \right|
    & = \left| \left( \widehat\nu_a^{(1)}-\nu_a \right) \widehat\nu_{a'}^{(2)} + \nu_a \left(
    \widehat\nu_{a'}^{(2)}-\nu_{a'} \right)\right| \\
    & \le \left| \widehat\nu_a^{(1)}-\nu_a \right| \left| \widehat\nu_{a'}^{(2)} \right|
    + |\nu_a| \left| \widehat\nu_{a'}^{(2)}-\nu_{a'} \right|\\
    & \le 2t_{1,b}.
\end{align*}
The same bound holds for $\widehat\nu_a^{(2)}\widehat\nu_{a'}^{(1)}$. Combining these bounds with \cref{eq:A-crossfit,eq:A-pauli-decomp} gives
\begin{align*}
    \max_{a,a'} \left| \left( \widehat A_{b,k_S}-A_{b,k_S}\right)_{aa'} \right| &\le t_{0,b}+2t_{1,b} \\
    &= (4+\sqrt{2}) \sqrt{ \frac{ \log\left(2K_{A,b}/\delta_{A,b}\right) }{ s_{A,b}}}.
\end{align*}
Since $\widehat A_{b,k_S}-A_{b,k_S}$ is symmetric,
\begin{align*}
    \norm{ \widehat A_{b,k_S}-A_{b,k_S} }_{\op} &\le \norm{ \widehat A_{b,k_S}-A_{b,k_S} }_{\infty} \\
    &\le m_b \max_{a,a'}\left| \left( \widehat A_{b,k_S}-A_{b,k_S} \right)_{aa'} \right|.
\end{align*}
Combining this with the entrywise bound above proves the lemma.
\end{proof}

For the response estimator, let $s_{B,b}$ be the minimum sample count among the shifted Pauli expectations used to construct $\widehat B_{b,k_S}$.

\begin{lemma}[Response-matrix concentration]
\label{lem:B-concentration}
Assume that the measurement outcomes from the $+$ and $-$ shifted circuits are independent. With probability at least $1-\delta_{B,b}$, the response-matrix estimation error satisfies
\begin{align*}
    \epsilon_{B,b} &= \norm{ \widehat B_{b,k_S}-B_{b,k_S}}_{\op}\\
    &\le 2 \sqrt{ \frac{ p_bm_b \log\left(2p_bm_b/\delta_{B,b}\right)}{ s_{B,b}} }.
\end{align*}
\end{lemma}

\begin{proof}
For a fixed pair $(j,a)$, let
\begin{align*}
    \Delta_{ja} = \left( \widehat B_{b,k_S}-B_{b,k_S} \right)_{ja}.
\end{align*}
By \cref{eq:B-parameter-shift,eq:B-finite-shot},
\begin{align*}
    \Delta_{ja} = \left( \widehat\nu_{ja}^{+}-\nu_{ja}^{+}\right) -
    \left( \widehat\nu_{ja}^{-}-\nu_{ja}^{-} \right).
\end{align*}
Each shifted expectation uses at least $s_{B,b}$ independent samples. Since the $+$ and $-$ shifted estimates are independent, Hoeffding's inequality gives, for every $t>0$,
\begin{align*}
    \Pr\left( |\Delta_{ja}|\ge t \right) \le 2\exp\left( -\frac{s_{B,b}t^2}{4} \right).
\end{align*}

To apply a union bound over the $p_bm_b$ entries, we bound the failure probability of each entry by $\delta_{B,b}/(p_bm_b)$. We choose $t_{B,b}$ so that
\begin{align*}
    2\exp\left( -\frac{s_{B,b}t_{B,b}^2}{4} \right) = \frac{\delta_{B,b}}{p_bm_b}.
\end{align*}
By solving we get,
\begin{align*}
    t_{B,b} = 2 \sqrt{ \frac{ \log\left(2p_bm_b/\delta_{B,b}\right)}{s_{B,b}}}.
\end{align*}
The union bound then shows that, with probability at least
$1-\delta_{B,b}$,
\begin{align*}
    \max_{j,a}|\Delta_{ja}|
    \le
    t_{B,b}.
\end{align*}
Finally,
\begin{align*}
    \norm{
        \widehat B_{b,k_S}-B_{b,k_S}
    }_{\op}
    &\le
    \norm{
        \widehat B_{b,k_S}-B_{b,k_S}
    }_{F}
    \\
    &\le
    \sqrt{p_bm_b}\,
    \max_{j,a}|\Delta_{ja}|.
\end{align*}
Substituting the bound on $\max_{j,a}|\Delta_{ja}|$ proves the lemma.
\end{proof}

\subsection{Local-metric stability}
Let $\beta_b=\norm{B_{b,k_S}}_{\op}$. By \cref{eq:B-parameter-shift},
\begin{align*}
    \left|(B_{b,k_S})_{ja}\right| &= \left|\nu_{ja}^{+}-\nu_{ja}^{-} \right|
    \le |\nu_{ja}^{+}|+|\nu_{ja}^{-}| \le 2.
\end{align*}
Since $B_{b,k_S}$ has $p_bm_b$ entries,
\begin{align*}
    \beta_b &= \norm{B_{b,k_S}}_{\op} \le \norm{B_{b,k_S}}_F \\
    &\le \sqrt{p_bm_b} \max_{j,a} \left| (B_{b,k_S})_{ja} \right| \\
    & \le
    2\sqrt{p_bm_b}.
\end{align*}

Before adding the ridge, we replace $\widehat A_{b,k_S}$ by its PSD projection, as in \cref{eq:finite-shot-local-metric}.

\begin{proposition}[Finite-shot stability of a local block]
\label{prop:local-metric-stability}
For $\gamma>0$, assume
\begin{align*}
    \norm{ \widehat A_{b,k_S}-A_{b,k_S}}_{\op} &\le \epsilon_{A,b},
    & \norm{ \widehat B_{b,k_S}-B_{b,k_S} }_{\op} &\le \epsilon_{B,b}.
\end{align*}
Then
\begin{align*}
    \norm{ \widehat F_{b,k_S,\gamma} - F_{b,k_S,\gamma}}_{\op} \le
    \frac{ 2\beta_b\epsilon_{B,b} + \epsilon_{B,b}^2 }{\gamma} + \frac{ 2\beta_b^2\epsilon_{A,b} }{\gamma^2}.
\end{align*}
\end{proposition}

\begin{proof}
Since $A_{b,k_S}\succeq0$, Weyl's inequality gives
\begin{align*}
    \lambda_{\min} \left( \widehat A_{b,k_S} \right) 
    &\ge \lambda_{\min} \left(A_{b,k_S} \right) - \norm{ \widehat A_{b,k_S}-A_{b,k_S}}_{\op} \\
    &\ge -\epsilon_{A,b}.
\end{align*}
The PSD projection replaces the negative eigenvalues of $\widehat A_{b,k_S}$ by zero. Therefore,
\begin{align*}
    \norm{ \Pi_{\succeq0}\left(\widehat A_{b,k_S}\right)-\widehat A_{b,k_S}}_{\op} &=
    \max\CurB{0, -\lambda_{\min}\left(\widehat A_{b,k_S}\right) } \le \epsilon_{A,b}.
\end{align*}
Adding and subtracting $\widehat A_{b,k_S}$ and applying the triangle inequality gives
\begin{align}
    \norm{ \Pi_{\succeq0}\left(\widehat A_{b,k_S}\right) - A_{b,k_S} }_{\op}
    &\le \norm{ \Pi_{\succeq0}\left(\widehat A_{b,k_S}\right) - \widehat A_{b,k_S} }_{\op}
    + \norm{ \widehat A_{b,k_S}-A_{b,k_S} }_{\op} \nonumber \\
    &\le 2\epsilon_{A,b}.
    \label{eq:A-projection-error}
\end{align}

Let
\begin{align*}
    M_b &= A_{b,k_S}+\gamma I, & 
    \widehat M_b &= \Pi_{\succeq0} \left( \widehat A_{b,k_S} \right) + \gamma I.
\end{align*}
Both matrices satisfy $M_b\succeq\gamma I$ and $\widehat M_b\succeq\gamma I$. So their smallest eigenvalues are at least $\gamma$, and
\begin{align*}
    \norm{M_b^{-1}}_{\op} &\le \frac{1}{\gamma}, & \norm{\widehat M_b^{-1}}_{\op} &\le \frac{1}{\gamma}.
\end{align*}
Using the resolvent identity we get,
\begin{align*}
    \widehat M_b^{-1}-M_b^{-1} = \widehat M_b^{-1} \left( M_b-\widehat M_b \right)M_b^{-1}.
\end{align*}
Also,
\begin{align*}
    \widehat M_b-M_b = \Pi_{\succeq0}\left(\widehat A_{b,k_S}\right) - A_{b,k_S},
\end{align*}
so \cref{eq:A-projection-error} gives $\norm{\widehat M_b-M_b}_{\op}\le2\epsilon_{A,b}$. Combining these bounds gives
\begin{align*}
    \norm{ \widehat M_b^{-1}-M_b^{-1} }_{\op}
    &\le \norm{\widehat M_b^{-1}}_{\op} \norm{\widehat M_b-M_b}_{\op}\norm{M_b^{-1}}_{\op}\\
    &\le \frac{2\epsilon_{A,b}}{\gamma^2}.
\end{align*}

The population and estimated block metrics are
\begin{align*}
    F_{b,k_S,\gamma} &= B_{b,k_S}M_b^{-1}B_{b,k_S}^{\top},\\ 
    \widehat F_{b,k_S,\gamma} &= \widehat B_{b,k_S}\widehat M_b^{-1} \widehat B_{b,k_S}^{\top}.
\end{align*}

To bound the estimation error, we expand $\widehat F_{b,k_S,\gamma}-F_{b,k_S,\gamma}$ by adding and subtracting $B_{b,k_S}\widehat M_b^{-1}\widehat B_{b,k_S}^{\top}$ and $B_{b,k_S}\widehat M_b^{-1}B_{b,k_S}^{\top}$
\begin{align*}
    \widehat F_{b,k_S,\gamma} - F_{b,k_S,\gamma} &= 
    \left( \widehat B_{b,k_S}-B_{b,k_S} \right) \widehat M_b^{-1}\widehat B_{b,k_S}^{\top} \\
    &+ B_{b,k_S} \widehat M_b^{-1} \left( \widehat B_{b,k_S}-B_{b,k_S} \right)^{\top}\\
    &+ B_{b,k_S} \left( \widehat M_b^{-1}-M_b^{-1} \right)B_{b,k_S}^{\top}.
\end{align*}
The triangle inequality gives
\begin{align*}
    \norm{\widehat B_{b,k_S}}_{\op} 
    &\le \norm{B_{b,k_S}}_{\op} + \norm{ \widehat B_{b,k_S}-B_{b,k_S}}_{\op} \\
    &\le \beta_b+\epsilon_{B,b}.
\end{align*}

Applying the norm bounds to the three terms above yields
\begin{align*}
    \norm{ \widehat F_{b,k_S,\gamma} - F_{b,k_S,\gamma}}_{\op}
    &\le \frac{ \epsilon_{B,b} \left( \beta_b+\epsilon_{B,b} \right)}{\gamma} + \frac{ \beta_b\epsilon_{B,b} }{\gamma} + \frac{ 2\beta_b^2\epsilon_{A,b} }{\gamma^2} \\
    &= \frac{ 2\beta_b\epsilon_{B,b} + \epsilon_{B,b}^2}{\gamma} + \frac{ 2\beta_b^2\epsilon_{A,b}}{\gamma^2}.
\end{align*}
This proves the proposition.
\end{proof}

\subsection{Local-block sample complexity}

Fix a target block-metric error $\varepsilon>0$. The local metric stability bound in \cref{prop:local-metric-stability} contains one term involving $\epsilon_{A,b}$ and two involving $\epsilon_{B,b}$. For $\beta_b>0$, it is sufficient to bound each of the three terms in \cref{prop:local-metric-stability} by $\varepsilon/3$. This gives
\begin{align*}
    \epsilon_{A,b} &\le \frac{\varepsilon\gamma^2}{6\beta_b^2},
    & \epsilon_{B,b} &\le \min\CurB{ \frac{\varepsilon\gamma}{6\beta_b},\sqrt{\frac{\varepsilon\gamma}{3}}}.
\end{align*}

By \cref{lem:A-concentration}, the first condition is satisfied if
\begin{align*}
    (4+\sqrt{2})m_b \sqrt{ \frac{ \log\left( 2K_{A,b}/\delta_{A,b}\right)}{s_{A,b}}}
    \le \frac{ \varepsilon\gamma^2}{6\beta_b^2}.
\end{align*}
Solving for $s_{A,b}$ gives
\begin{align*}
    s_{A,b} \ge 36(4+\sqrt{2})^2 \frac{m_b^2\beta_b^4}{\varepsilon^2\gamma^4}
    \log\left(\frac{2K_{A,b}}{\delta_{A,b}}
    \right).
\end{align*}

Similarly, \cref{lem:B-concentration} shows that the condition on $\epsilon_{B,b}$ is satisfied if
\begin{align*}
    2 \sqrt{\frac{p_bm_b\log\left(2p_bm_b/\delta_{B,b}\right)}{s_{B,b}}}
    \le\min\left\{\frac{\varepsilon\gamma}{6\beta_b},\sqrt{\frac{\varepsilon\gamma}{3}}\right\}.
\end{align*}
Solving for $s_{B,b}$ gives
\begin{align*}
    s_{B,b}\ge p_bm_b \log\left(\frac{2p_bm_b}{\delta_{B,b}}\right)
    \max\CurB{\frac{144\beta_b^2}{\varepsilon^2\gamma^2},\frac{12}{\varepsilon\gamma}}.
\end{align*}

Up to numerical constants, the sufficient sample counts can be written as
\begin{align}
    s_{A,b} &= O\left[ \frac{m_b^2\beta_b^4}{\varepsilon^2\gamma^4}
    \log\left(\frac{2K_{A,b}}{\delta_{A,b}}\right)\right],
    \label{eq:NA-sufficient} \\
    s_{B,b}&= O\left[ p_bm_b \log\left( \frac{ 2p_bm_b}{\delta_{B,b}}\right)
    \max\CurB{\frac{\beta_b^2}{\varepsilon^2\gamma^2},\frac{1}{\varepsilon\gamma}}\right].
    \label{eq:NB-sufficient}
\end{align}

If $\beta_b=0$, the stability bound reduces to $\epsilon_{B,b}^2/\gamma$. So no accuracy condition on $\widehat A_{b,k_S}$ is needed, and only the $1/(\varepsilon\gamma)$ term in \cref{eq:NB-sufficient} remains.

The quantities $s_{A,b}$ and $s_{B,b}$ are the minimum sample counts for the required Pauli expectations, rather than total circuit-shot counts. A conservative independent-block construction uses all $3^{|w_b|}$ product-Pauli settings on the unshifted circuit for $A_{b,k_S}$ and on both shifted circuits for each of the $p_b$ parameters for $B_{b,k_S}$. For this construction, the total number of circuit shots required for block $b$ satisfies
\begin{align}
    N_b^{\rm ind} \le 3^{|w_b|} \left(s_{A,b}+2p_bs_{B,b}\right).
    \label{eq:local-acquisition-bound}
\end{align}
This schedule is sufficient but not necessarily optimal, since compatible measurements can be reused across observables and overlapping blocks.

\subsection{Fixed-locality scaling}
\label{app:fixed_locality_scaling}

The local bounds extend to the full block-local metric through its direct-sum structure:
\begin{align}
    \norm{ \widehat F_{\rm blk}^{(r,k_S,\gamma)} - F_{\rm blk}^{(r,k_S,\gamma)}}_{\op}
    = \max_{1\le b\le n_B} \norm{ \widehat F_{b,k_S,\gamma}-F_{b,k_S,\gamma}}_{\op}.
    \label{eq:block-max-error}
\end{align}
Here, the dependence of each block metric on $r$ is implicit through $w_b=w_r(q_b)$.

\begin{corollary}[Fixed-locality finite-shot scaling]
\label{cor:fixed-locality-scaling}
Suppose $r$, $k_S$, and $\gamma>0$ are fixed independently of $n$, and assume
\begin{align*}
    \max_b|w_r(q_b)| &= O(1), & \max_b|\cB_b|&=O(1),& n_B &=O(n).
\end{align*}
Then, for every $\varepsilon,\delta\in(0,1)$, there exists a local product-Pauli measurement schedule such that
\begin{align*}
    \Pr\left[\norm{\widehat F_{\rm blk}^{(r,k_S,\gamma)}-F_{\rm blk}^{(r,k_S,\gamma)}}_{\op}
    \le\varepsilon\right] \ge 1-\delta.
\end{align*}
A sufficient number of circuit shots is
\begin{align}
    N_{\rm geom} = O\left[n\log\left(\frac{n}{\delta}\right)
        \left( \frac{1}{\varepsilon^2\gamma^4} + \frac{1}{\varepsilon^2\gamma^2}+ \frac{1}{\varepsilon\gamma} \right) \right].
    \label{eq:gamma-dependent-shot-scaling}
\end{align}
For fixed $\gamma>0$ and $\varepsilon\in(0,1)$, this reduces to
\begin{align}
    N_{\rm geom} &= O\left( \frac{n}{\varepsilon^2} \log\frac{n}{\delta} \right).
    \label{eq:linear-finite-shot-scaling-explicit}
\end{align}

\end{corollary}

\begin{proof}
The bounded-window assumption and fixed $k_S$ give
\begin{align*}
    m_b = \sum_{\ell=1}^{\min\{k_S,|w_b|\}} \binom{|w_b|}{\ell}3^\ell = O(1).
\end{align*}
The bounded-block assumption gives
\begin{align*}
    p_b = |\cB_b| = O(1),
\end{align*}
and therefore
\begin{align*}
    \beta_b
    \le
    2\sqrt{p_bm_b}
    =
    O(1).
\end{align*}
Moreover, \cref{eq:KA-def} and $|\cQ_b|\le 4^{|w_b|}-1$ imply
\begin{align*}
    K_{A,b} = O(1).
\end{align*}
Thus $m_b$, $p_b$, $\beta_b$, and $K_{A,b}$ are all $O(1)$, and a complete product-Pauli schedule also contains at most $3^{|w_b|}=O(1)$ measurement settings.

For every block, choose
\begin{align*}
    \delta_{A,b} = \delta_{B,b} = \frac{\delta}{2n_B}.
\end{align*}
Since $K_{A,b}$, $p_b$, and $m_b$ are all $O(1)$,
\begin{align*}
    \log\left( \frac{2K_{A,b}}{\delta_{A,b}}\right)
    &= \log\left( \frac{4K_{A,b}n_B}{\delta}\right) = O\left( \log\frac{n_B}{\delta} \right),\\
    \log\left(\frac{2p_bm_b}{\delta_{B,b}}\right)
    &=\log\left(\frac{4p_bm_bn_B}{\delta}\right)=O\left(\log\frac{n_B}{\delta}\right).
\end{align*}
Substituting these bounds into \cref{eq:NA-sufficient,eq:NB-sufficient} and using \cref{eq:local-acquisition-bound} gives
\begin{align*}
    N_b^{\rm ind} = O\left[ \log\left( \frac{n_B}{\delta} \right)
    \left(\frac{1}{\varepsilon^2\gamma^4} + \frac{1}{\varepsilon^2\gamma^2} + \frac{1}{\varepsilon\gamma} \right) \right]
\end{align*}
for every block.

The probability that any score-Gram or response concentration event fails is at most
\begin{align*}
    \sum_{b=1}^{n_B} \left( \delta_{A,b}+\delta_{B,b} \right)=\delta.
\end{align*}
Hence, with probability at least $1-\delta$, every block has estimation error at most $\varepsilon$. By \cref{eq:block-max-error}, the full block-local metric has the same error bound.

For the independent-block construction,
\begin{align*}
    N_{\rm geom} &= \sum_{b=1}^{n_B}N_b^{\rm ind} \\
    &= O\left[n_B\log\left(\frac{n_B}{\delta}\right)
    \left(
            \frac{1}{\varepsilon^2\gamma^4}
            +
            \frac{1}{\varepsilon^2\gamma^2}
            +
            \frac{1}{\varepsilon\gamma}
        \right)
    \right]\\
    &=
    O\left[n\log\left(\frac{n}{\delta}\right)
        \left(
            \frac{1}{\varepsilon^2\gamma^4}
            +
            \frac{1}{\varepsilon^2\gamma^2}
            +
            \frac{1}{\varepsilon\gamma}
        \right)
    \right],
\end{align*}
where the last line uses $n_B=O(n)$. This proves \cref{eq:gamma-dependent-shot-scaling}.

Finally, because $\gamma>0$ is fixed, the powers of $\gamma^{-1}$ are constants. Since $\varepsilon\in(0,1)$, $1/\varepsilon\le1/\varepsilon^2$. Therefore, \cref{eq:gamma-dependent-shot-scaling} reduces to \cref{eq:linear-finite-shot-scaling-explicit}.
\end{proof}

This result controls the estimation error relative to the regularized metric $F_{\rm blk}^{(r,k_S,\gamma)}$. Comparison with the unregularized metric $F_{\rm blk}^{(r,k_S)}$ also requires the ridge-bias bound in \cref{prop:score-ridge}.

\begin{remark}[Dense interaction graphs]
\label{rem:dense-connectivity}
The corollary assumes that the window sizes remain bounded independently of $n$. This holds for bounded-degree interaction graphs at fixed $r$. For an all-to-all interaction graph, however, $w_r(q)=V$ for every $r\ge1$, so the assumption fails and the fixed-locality finite-shot bound does not apply.

Keeping $k_S$ fixed still limits the score dimension to
\begin{align*}
    m_b = \sum_{\ell=1}^{k_S} \binom{n}{\ell}3^\ell = O(n^{k_S}),
\end{align*}
instead of $4^n-1$. Thus the score-space construction remains well defined, but the $O(n\log n)$ metric-estimation bound at fixed accuracy and confidence no longer follows from \cref{cor:fixed-locality-scaling}.
\end{remark}

\subsection{Measurement reuse}
\label{app:measurement_reuse}
\paragraph{Reuse across score-Gram matrices.}
The scaling bound in \cref{app:fixed_locality_scaling} assumes that each block is measured independently. For the score-Gram matrices, a single product-Pauli measurement of the full $n$-qubit system can provide data for several local windows. Let $\chi=(\chi_1,\ldots,\chi_n)$, with $\chi_j\in\CurB{X,Y,Z}$, denote the Pauli basis measured on each qubit. The outcomes from one such setting can be used to estimate any local Pauli observable whose nonidentity factors agree with $\chi$, and therefore can contribute to entries of $A_{b,k_S}$ for multiple blocks.

On a metric-refresh iteration, let $s_b(\chi)$ denote the number of shots required by block $b$ from setting $\chi$, with $s_b(\chi)=0$ when that setting is not needed. Since the same outcomes can be reused by all compatible blocks, it is sufficient to take $\max_b s_b(\chi)$ shots for
setting $\chi$. Hence,
\begin{align*}
    \sum_{\chi}\max_b s_b(\chi) \le \sum_{\chi}\sum_{b=1}^{n_B}s_b(\chi).
\end{align*}

For example, suppose two overlapping windows require measurements $X_1Z_2$ and $Z_2Y_3$. Both are compatible with the full-system setting $\chi=(X,Z,Y,\ldots)$, so the same circuit shots provide data for both windows. In contrast, $X_1Z_2$ and $X_2Y_3$ cannot be obtained from the same setting because they require different measurement bases on qubit $2$. Thus the same unshifted measurements can be reused across blocks.

\paragraph{Reuse between response and gradient estimation.}
Both the response matrix and the gradient are estimated from parameter-shifted circuits. On a metric-refresh iteration, measurements used to estimate $B_{b,k_S}$ may therefore also contribute to the gradient when the required Pauli measurement settings are compatible. These forms of reuse can reduce the practical shot cost relative to measuring all quantities independently.

\paragraph{Relation to target-aware Pauli measurement.}
The measurement scheme above is tailored to the Pauli observables required by the retained local score spaces. This is related to target-aware strategies such as derandomized and locally biased classical shadows~\citep{huang2021efficient,hadfield2022measurements}. Rather than sampling local Pauli bases uniformly, we use the settings required by the score-Gram and response estimators and reuse compatible measurements across targets. More optimized derandomized or biased schedules may further reduce the measurement cost when the retained target set is sparse.

\section{Convergence analysis}
\label{app:convergence}

The convergence analysis follows standard smooth nonconvex stochastic optimization arguments~\citep{ghadimi2013stochastic,bottou2018optimization}, adapted here to the regularized block-local preconditioner.

Throughout this section, the noise parameters $\eta$ are fixed. For $t=0,\ldots,t_{\max}-1$, let
\begin{align*}
    M_t &= \widehat F_{\rm blk}^{t}+\mu I, & g_\eta^t &= \nabla C_\eta(\vtheta^t),
    & \widehat g_\eta^t &= g_\eta^t+\xi_t.
\end{align*}
The QNG update is
\begin{align*}
    \vtheta^{t+1} = \vtheta^t - \alpha M_t^{-1}\widehat g_\eta^t.
\end{align*}
We assume
\begin{align}
    \EXP{ \xi_t \mid \vtheta^t,M_t} &= 0, &
    \EXP{ \norm{\xi_t}_2^2 \mid \vtheta^t,M_t } &\le \sigma_{g_\eta}^2.
    \label{eq:conv-gradient-noise-app}
\end{align}
\cref{eq:conv-gradient-noise-app} is guaranteed by an independent gradient-estimation batch and remains valid under any measurement-reuse scheme that preserves conditional unbiasedness. The measurement-reuse scheme used in our experiments is covered separately by \cref{thm:reuse-convergence} under the moment bounds stated there.

\subsection{Spectral bounds}

\begin{lemma}[Uniform spectral bounds]
\label{lem:conv-spectral}
For every optimization iteration $t$,
\begin{align*}
    \mu I \preceq M_t \preceq \Lambda_{\max}I,
\end{align*}
where
\begin{align*}
    \Lambda_{\max} = \mu + \frac{4}{\gamma} \max_b \CurB{ |\cB_b| |\cS_{w_b,k_S}|}.
\end{align*}
\end{lemma}

\begin{proof}
Consider an iteration $t$ at which the metric is refreshed. For each block, define
\begin{align*}
    \widetilde A_{b,k_S}^t = \Pi_{\succeq0} \left(\widehat A_{b,k_S}^t\right).
\end{align*}
Then
\begin{align*}
    \widehat F_{b,k_S,\gamma}^t = \widehat B_{b,k_S}^t\left(\widetilde A_{b,k_S}^t+\gamma I \right)^{-1} \widehat B_{b,k_S}^{t\top}.
\end{align*}
Since $\widetilde A_{b,k_S}^t\succeq0$ and $\gamma>0$,
\begin{align*}
    \widetilde A_{b,k_S}^t+\gamma I \succeq \gamma I \succ 0.
\end{align*}
Inversion reverses the Loewner order for positive-definite matrices, so
\begin{align*}
    0 \prec \left( \widetilde A_{b,k_S}^t+\gamma I \right)^{-1} \preceq \frac1\gamma I.
\end{align*}
For any vector $x$ we can write,
\begin{align*}
    x^\top \widehat F_{b,k_S,\gamma}^t x = \left(\widehat B_{b,k_S}^{t\top}x\right)^\top \left(\widetilde A_{b,k_S}^t+\gamma I\right)^{-1} \left(\widehat B_{b,k_S}^{t\top}x\right) 
    \ge 0.
\end{align*}
Hence $\widehat F_{b,k_S,\gamma}^t \succeq 0$.

Now we have,
\begin{align}
    \norm{\widehat F_{b,k_S,\gamma}^t}_{\op} &\le \norm{\widehat B_{b,k_S}^t}_{\op}^2 
    \norm{ \left(\widetilde A_{b,k_S}^t+\gamma I\right)^{-1}}_{\op}\nonumber\\
    &\le \frac{ \norm{\widehat B_{b,k_S}^t}_{\op}^2}{\gamma}.
    \label{eq:conv-block-upper-1}
\end{align}

Let $p_b = |\cB_b|$ and $m_b = |\cS_{w_b,k_S}|$. Each entry of $\widehat B_{b,k_S}^t$ is the difference of two empirical Pauli means, each lying in $[-1,1]$: 
\begin{align*}
    \left| \left( \widehat B_{b,k_S}^t\right)_{ja} \right| \le 2.
\end{align*}
Therefore,
\begin{align*}
    \norm{ \widehat B_{b,k_S}^t }_{\op}^2 \le \norm{\widehat B_{b,k_S}^t}_F^2 \le 4p_bm_b.
\end{align*}
Combining this with \cref{eq:conv-block-upper-1} gives
\begin{align}
    \norm{ \widehat F_{b,k_S,\gamma}^t }_{\op} \le \frac{4p_bm_b}{\gamma}.
    \label{eq:conv-block-upper}
\end{align}

The empirical metric is a direct sum,
\begin{align*}
    \widehat F_{\rm blk}^{t} = \bigoplus_{b=1}^{n_B} \widehat F_{b,k_S,\gamma}^t.
\end{align*}
Direct sums preserve positive semidefiniteness, and the operator norm of a block-diagonal matrix is the maximum operator norm of its blocks. Therefore,
\begin{align*}
    \widehat F_{\rm blk}^{t} &\succeq0,\\
    \norm{ \widehat F_{\rm blk}^{t} }_{\op} &= \max_b \norm{ \widehat F_{b,k_S,\gamma}^t}_{\op}\\
    & \le \frac4\gamma \max_b \CurB{p_bm_b}.
\end{align*}
Because $\widehat F_{\rm blk}^{t}$ is positive semidefinite, the operator-norm bound implies
\begin{align*}
    0 \preceq \widehat F_{\rm blk}^{t} \preceq \frac4\gamma \max_b \CurB{ p_bm_b} I.
\end{align*}
Adding $\mu I$ yields
\begin{align*}
    \mu I \preceq M_t = \widehat F_{\rm blk}^{t}+\mu I \preceq \left( \mu + \frac4\gamma \max_b
    \CurB{ p_bm_b}\right)I.
\end{align*}
By the definitions of $p_b$ and $m_b$, this upper bound is $\Lambda_{\max}I$. 

The bound above holds whenever the metric is refreshed. At non-refresh iterations, the algorithm reuses the most recently refreshed metric, so the same spectral bound holds at every optimization iteration $t$. 
\end{proof}

\subsection{Expected one-step descent}

\begin{lemma}[Expected one-step descent]
\label{lem:one-step-descent}
Assume that $C_\eta$ is $L_C$-smooth and that \cref{eq:conv-gradient-noise-app} holds. If $0<\alpha\le\mu/L_C$, then
\begin{align}
    \EXP{ C_\eta(\vtheta^{t+1})\mid\vtheta^t,M_t } \le
    C_\eta(\vtheta^t)- \frac{\alpha}{2} (g_\eta^t)^\top M_t^{-1}g_\eta^t
    + \frac{ L_C\alpha^2 }{2\mu^2} \sigma_{g_\eta}^2.
    \label{eq:one-step-descent}
\end{align}
\end{lemma}

\begin{proof}
Condition on $(\vtheta^t,M_t)$ and write
\begin{align*}
    g_\eta^t &= \nabla C_\eta(\vtheta^t), 
    & \Delta_t &= \vtheta^{t+1}-\vtheta^t = -\alpha M_t^{-1}(g_\eta^t+\xi_t).
\end{align*}
By $L_C$-smoothness,
\begin{align}
    C_\eta(\vtheta^{t+1}) \le C_\eta(\vtheta^t) + (g_\eta^t)^\top\Delta_t +
    \frac{L_C}{2} \norm{\Delta_t}_2^2.
    \label{eq:conv-smoothness}
\end{align}

For the linear term,
\begin{align}
    \EXP{(g_\eta^t)^\top\Delta_t\mid\vtheta^t,M_t} 
    &= -\alpha (g_\eta^t)^\top M_t^{-1} \EXP{ g_\eta^t+\xi_t \mid \vtheta^t,M_t } \nonumber\\
    &= -\alpha (g_\eta^t)^\top M_t^{-1}g_\eta^t,
    \label{eq:conv-linear}
\end{align}
where the second equality uses $\EXP{\xi_t\mid\vtheta^t,M_t}=0$.

For the quadratic term,
\begin{align*}
    \norm{\Delta_t}_2^2 = \alpha^2 (g_\eta^t+\xi_t)^\top M_t^{-2} (g_\eta^t+\xi_t).
\end{align*}
Taking conditional expectation and using $\EXP{\xi_t\mid\vtheta^t,M_t}=0$ gives
\begin{align}
    \EXP{ \norm{\Delta_t}_2^2 \mid \vtheta^t,M_t } &= \alpha^2 (g_\eta^t)^\top M_t^{-2}g_\eta^t \nonumber\\
    &\quad+ \alpha^2 \EXP{ \xi_t^\top M_t^{-2}\xi_t \mid \vtheta^t,M_t }.
    \label{eq:conv-quadratic}
\end{align}

By \cref{lem:conv-spectral}, $M_t\succeq\mu I$. Hence every eigenvalue of $M_t$ is at least $\mu$, which implies
\begin{align*}
    M_t^{-2} \preceq \frac1\mu M_t^{-1}.
\end{align*}
Therefore,
\begin{align}
    (g_\eta^t)^\top M_t^{-2}g_\eta^t \le \frac1\mu (g_\eta^t)^\top M_t^{-1}g_\eta^t.
    \label{eq:conv-signal}
\end{align}

The same spectral bound gives
\begin{align*}
    \norm{M_t^{-1}}_{\op} \le \frac1\mu.
\end{align*}
Consequently,
\begin{align}
    \EXP{ \xi_t^\top M_t^{-2}\xi_t \mid \vtheta^t,M_t }
    &\le \frac1{\mu^2} \EXP{ \norm{\xi_t}_2^2 \mid \vtheta^t,M_t } \nonumber\\
    &\le \frac{\sigma_{g_\eta}^2}{\mu^2}.
    \label{eq:conv-noise}
\end{align}

Substituting
\cref{eq:conv-linear,eq:conv-signal,eq:conv-noise} into \cref{eq:conv-smoothness} yields
\begin{align*}
    \EXP{C_\eta(\vtheta^{t+1})\mid\vtheta^t,M_t}
    &\le C_\eta(\vtheta^t) - \alpha \left( 1-\frac{L_C\alpha}{2\mu} \right) (g_\eta^t)^\top M_t^{-1}g_\eta^t \\
    &\quad+ \frac{ L_C\alpha^2}{2\mu^2}\sigma_{g_\eta}^2.
\end{align*}
Since $\alpha\le\mu/L_C$,
\begin{align*}
    1-\frac{L_C\alpha}{2\mu}\ge \frac12.
\end{align*}
This proves \cref{eq:one-step-descent}.
\end{proof}

\subsection{Proof of \cref{thm:stationary-convergence}}

\begin{proof}
Taking total expectation in \cref{eq:one-step-descent} gives
\begin{align}
    \EXP{C_\eta(\vtheta^t)-C_\eta(\vtheta^{t+1})}
    \ge \frac{\alpha}{2} \EXP{(g_\eta^t)^\top M_t^{-1}g_\eta^t}-
    \frac{ L_C\alpha^2}{2\mu^2}\sigma_{g_\eta}^2.
    \label{eq:conv-progress}
\end{align}

By \cref{lem:conv-spectral},
\begin{align*}
    M_t \preceq \Lambda_{\max}I.
\end{align*}
Since $M_t\succ0$, inversion reverses the Loewner order:
\begin{align*}
    M_t^{-1} \succeq \frac1{\Lambda_{\max}}I.
\end{align*}
Hence
\begin{align}
    (g_\eta^t)^\top M_t^{-1}g_\eta^t \ge \frac1{\Lambda_{\max}} \norm{g_\eta^t}_2^2.
    \label{eq:conv-gradient-lower}
\end{align}

Substituting \cref{eq:conv-gradient-lower} into \cref{eq:conv-progress} and summing over
$t=0,\ldots,t_{\max}-1$ gives
\begin{align*}
    \frac{\alpha}{2\Lambda_{\max}} \sum_{t=0}^{t_{\max}-1}\EXP{\norm{g_\eta^t}_2^2}
    &\le C_\eta(\vtheta^0) - \EXP{C_\eta(\vtheta^{t_{\max}})} \nonumber\\
    &\quad+ \frac{ L_C\alpha^2t_{\max}}{2\mu^2}\sigma_{g_\eta}^2.
\end{align*}

Since $C_\eta$ is bounded below by $C_{\inf}$,
\begin{align*}
    \EXP{C_\eta(\vtheta^{t_{\max}})} \ge C_{\inf}.
\end{align*}
Therefore,
\begin{align*}
    \frac{\alpha}{2\Lambda_{\max}} \sum_{t=0}^{t_{\max}-1}\EXP{ \norm{g_\eta^t}_2^2}
    \le C_\eta(\vtheta^0)-C_{\inf} + \frac{L_C\alpha^2t_{\max}}{2\mu^2} \sigma_{g_\eta}^2.
\end{align*}

Dividing by $\alpha t_{\max}/(2\Lambda_{\max})$ yields
\begin{align*}
    \frac1{t_{\max}} \sum_{t=0}^{t_{\max}-1}\EXP{\norm{g_\eta^t}_2^2}
    \le \frac{2\Lambda_{\max}\left(C_\eta(\vtheta^0)-C_{\inf}\right)}{\alpha t_{\max}}
    +\frac{L_C\alpha\Lambda_{\max}}{\mu^2}\sigma_{g_\eta}^2.
\end{align*}

Finally,
\begin{align*}
    \min_{0\le t<t_{\max}}\EXP{\norm{g_\eta^t}_2^2} \le
    \frac1{t_{\max}} \sum_{t=0}^{t_{\max}-1} \EXP{\norm{g_\eta^t}_2^2}.
\end{align*}
Using $g_\eta^t=\nabla C_\eta(\vtheta^t)$ proves \cref{thm:stationary-convergence}.
\end{proof}

\subsection{Extension to measurement reuse}
\label{app:convergence-reuse}

At metric-refresh iterations, the response measurements may also be used to estimate the gradient. In this case, the total gradient-estimation error $\xi_t=\widehat g_\eta^t-g_\eta^t$ may not be conditionally unbiased given $(\vtheta^t,M_t)$. For this extension, we define
\begin{align}
    b_t &= \EXP{\xi_t\mid\vtheta^t,M_t}, & \zeta_t &= \xi_t-b_t.
    \label{eq:reuse-decomposition}
\end{align}
Then
\begin{align*}
    \xi_t &= b_t+\zeta_t, & \widehat g_\eta^t &= g_\eta^t+b_t+\zeta_t, &
    \EXP{\zeta_t\mid\vtheta^t,M_t} &=0.
\end{align*}
We assume that, at every iteration $t$,
\begin{align}
    \EXP{\norm{\zeta_t}_2^2\mid \vtheta^t,M_t} \le \sigma_{g_\eta}^2
    \label{eq:reuse-centered-noise}
\end{align}
At refresh iterations, we also assume that there exists $\beta_{\rm reuse} \ge 0$ satisfying
\begin{align}
    \EXP{\norm{b_t}_2^2} \le \beta_{\rm reuse}^2.
    \label{eq:reuse-bias-bound}
\end{align}
At non-refresh iterations, the gradient is estimated from fresh measurements that are independent of the stored metric conditional on $\vtheta^t$. Therefore,
\begin{align*}
    \EXP{\xi_t\mid\vtheta^t,M_t}=0,
\end{align*}
and hence $b_t=0$.

The finite-shot parameter-shift estimator is constructed from bounded Pauli measurement outcomes, so its mean-square error is uniformly bounded over the refresh iterations. Since $\xi_t=\widehat g_\eta^t-g_\eta^t$ and $b_t=\EXP{\xi_t\mid\vtheta^t,M_t}$,
\begin{align}
    \EXP{\norm{b_t}_2^2} &= \EXP{\norm{\EXP{\xi_t\mid\vtheta^t,M_t}}_2^2}
    \nonumber\\
    &\le \EXP{ \EXP{ \norm{\xi_t}_2^2 \mid\vtheta^t,M_t}}\nonumber\\
    &= \EXP{\norm{\xi_t}_2^2}.
    \label{eq:reuse-jensen}
\end{align}
The inequality follows from conditional Jensen's inequality, and the last equality follows from the tower property. Thus \cref{eq:reuse-bias-bound} holds for some finite $\beta_{\rm reuse}$.

\begin{theorem}[Convergence with measurement reuse]
\label{thm:reuse-convergence}
Under the spectral bounds in \cref{lem:conv-spectral}, assume that $C_\eta$ is $L_C$-smooth and bounded below by $C_{\inf}$, and that \cref{eq:reuse-centered-noise,eq:reuse-bias-bound} hold. Suppose the metric is refreshed every $R_{\rm ref}$ iterations and that non-refresh gradients use fresh conditionally unbiased measurements. If $0<\alpha\le\frac{\mu}{4L_C},$ then
\begin{align}
    \min_{0\le t<t_{\max}} \EXP{ \norm{\nabla C_\eta(\vtheta^t)}_2^2}
    \le& \frac{ 4\Lambda_{\max}\left(C_\eta(\vtheta^0)-C_{\inf}\right)}{\alpha t_{\max}}
    + \frac{ 2L_C\alpha\Lambda_{\max}}{\mu^2}\sigma_{g_\eta}^2\nonumber\\
    &+\frac{3\Lambda_{\max}\beta_{\rm reuse}^2}{\mu}\frac{\left\lceil t_{\max}/R_{\rm ref}\right\rceil}{t_{\max}}.
    \label{eq:reuse-convergence}
\end{align}
In particular, the final term is bounded by
\begin{align}
    \frac{3\Lambda_{\max}\beta_{\rm reuse}^2}{\mu}\left(\frac{1}{R_{\rm ref}}+\frac{1}{t_{\max}}\right).
    \label{eq:reuse-amortized-bias}
\end{align}
\end{theorem}

\begin{proof}
Condition on $(\vtheta^t,M_t)$ and write
\begin{align*}
    \Delta_t &= \vtheta^{t+1}-\vtheta^t = -\alpha M_t^{-1} \left(g_\eta^t+b_t+\zeta_t\right).
\end{align*}
By $L_C$-smoothness,
\begin{align}
    C_\eta(\vtheta^{t+1}) \le C_\eta(\vtheta^t) +(g_\eta^t)^\top\Delta_t +\frac{L_C}{2}\norm{\Delta_t}_2^2.
    \label{eq:reuse-smoothness}
\end{align}

Since $\EXP{\zeta_t\mid\vtheta^t,M_t}=0$, the conditional expectation of the linear term is
\begin{align}
    \EXP{ (g_\eta^t)^\top\Delta_t \mid \vtheta^t,M_t} = -\alpha(g_\eta^t)^\top M_t^{-1} \left(g_\eta^t+b_t\right).
    \label{eq:reuse-linear}
\end{align}
For the quadratic term, the cross term involving $\zeta_t$ vanishes after conditioning, so
\begin{align}
    \EXP{ \norm{\Delta_t}_2^2 \mid \vtheta^t,M_t }= & \alpha^2 \norm{M_t^{-1}(g_\eta^t+b_t)}_2^2 \nonumber\\
    &+ \alpha^2 \EXP{ \zeta_t^\top M_t^{-2}\zeta_t\mid \vtheta^t,M_t}.
    \label{eq:reuse-quadratic}
\end{align}
By \cref{lem:conv-spectral} and \cref{eq:reuse-centered-noise},
\begin{align}
    \EXP{\zeta_t^\top M_t^{-2}\zeta_t \mid \vtheta^t,M_t} \le \frac{\sigma_{g_\eta}^2}{\mu^2}.
    \label{eq:reuse-noise-bound}
\end{align}

The cross term satisfies
\begin{align}
    \left| (g_\eta^t)^\top M_t^{-1}b_t\right| &\le \frac12(g_\eta^t)^\top M_t^{-1}g_\eta^t +\frac12 b_t^\top M_t^{-1}b_t \nonumber\\
    &\le \frac12(g_\eta^t)^\top M_t^{-1}g_\eta^t +\frac{1}{2\mu}\norm{b_t}_2^2,
    \label{eq:reuse-cross-bound}
\end{align}
where the first inequality is Young's inequality in the $M_t^{-1}$ inner product. The second follows from
$M_t^{-1}\preceq\mu^{-1}I$ in \cref{lem:conv-spectral}. Moreover,
\begin{align}
    \norm{ M_t^{-1}(g_\eta^t+b_t)}_2^2 &\le 2\norm{M_t^{-1}g_\eta^t}_2^2 +2\norm{M_t^{-1}b_t}_2^2 \nonumber\\
    &\le \frac{2}{\mu} (g_\eta^t)^\top M_t^{-1}g_\eta^t +\frac{2}{\mu^2}\norm{b_t}_2^2.
    \label{eq:reuse-signal-bound}
\end{align}
Here we used $M_t^{-2}\preceq\mu^{-1}M_t^{-1}$ for the first term and $M_t^{-2}\preceq\mu^{-2}I$ for the second.

Substituting \cref{eq:reuse-linear,eq:reuse-quadratic,eq:reuse-noise-bound,eq:reuse-cross-bound,eq:reuse-signal-bound} into \cref{eq:reuse-smoothness} yields
\begin{align*}
    \EXP{ C_\eta(\vtheta^{t+1}) \mid \vtheta^t,M_t} \le & C_\eta(\vtheta^t) -\left(\frac{\alpha}{2}-\frac{L_C\alpha^2}{\mu}\right)(g_\eta^t)^\top M_t^{-1}g_\eta^t\\
    &+ \left( \frac{\alpha}{2\mu} +\frac{L_C\alpha^2}{\mu^2} \right) \norm{b_t}_2^2 + \frac{L_C\alpha^2}{2\mu^2} \sigma_{g_\eta}^2.
\end{align*}
When $\alpha\le\mu/(4L_C)$,
\begin{align*}
    \frac{\alpha}{2}-\frac{L_C\alpha^2}{\mu} &\ge\frac{\alpha}{4}, & \frac{\alpha}{2\mu}+\frac{L_C\alpha^2}{\mu^2} &\le\frac{3\alpha}{4\mu}.
\end{align*}
Therefore,
\begin{align}
    \EXP{ C_\eta(\vtheta^{t+1}) \mid \vtheta^t,M_t}\le& C_\eta(\vtheta^t)-\frac{\alpha}{4}(g_\eta^t)^\top M_t^{-1}g_\eta^t \nonumber\\
    &+ \frac{3\alpha}{4\mu}\norm{b_t}_2^2 + \frac{L_C\alpha^2}{2\mu^2} \sigma_{g_\eta}^2.
    \label{eq:reuse-one-step}
\end{align}

Taking total expectation, using
\begin{align*}
    (g_\eta^t)^\top M_t^{-1}g_\eta^t \ge \frac{1}{\Lambda_{\max}} \norm{g_\eta^t}_2^2,
\end{align*}
and summing \cref{eq:reuse-one-step} over $t=0,\ldots,t_{\max}-1$ gives
\begin{align*}
    \frac{\alpha}{4\Lambda_{\max}} \sum_{t=0}^{t_{\max}-1} \EXP{\norm{g_\eta^t}_2^2} \le& C_\eta(\vtheta^0)-C_{\inf} +\frac{3\alpha}{4\mu} \sum_{t=0}^{t_{\max}-1} \EXP{\norm{b_t}_2^2} \\
    &+ \frac{L_C\alpha^2t_{\max}}{2\mu^2} \sigma_{g_\eta}^2.
\end{align*}
Dividing by $\alpha t_{\max}/(4\Lambda_{\max})$ and using that the minimum is no larger than the average yields
\begin{align}
    \min_{0\le t<t_{\max}} \EXP{\norm{\nabla C_\eta(\vtheta^t)}_2^2} \le & \frac{ 4\Lambda_{\max} \left(C_\eta(\vtheta^0)-C_{\inf}\right) }{\alpha t_{\max}}
    + \frac{3\Lambda_{\max}}{\mu t_{\max}} \sum_{t=0}^{t_{\max}-1} \EXP{\norm{b_t}_2^2}
    \nonumber\\ 
    &+ \frac{2L_C\alpha\Lambda_{\max}}{\mu^2} \sigma_{g_\eta}^2.
    \label{eq:reuse-before-refresh-count}
\end{align}

The bias vanishes at non-refresh iterations. There are at most $\lceil t_{\max}/R_{\rm ref}\rceil$ refresh iterations, and hence
\begin{align*}
    \sum_{t=0}^{t_{\max}-1} \EXP{\norm{b_t}_2^2} \le \left\lceil \frac{t_{\max}}{R_{\rm ref}} \right\rceil
    \beta_{\rm reuse}^2.
\end{align*}
Substitution into \cref{eq:reuse-before-refresh-count} proves \cref{eq:reuse-convergence}. Finally,
\begin{align*}
    \frac{\lceil t_{\max}/R_{\rm ref}\rceil}{t_{\max}} \le \frac{1}{R_{\rm ref}}+ \frac{1}{t_{\max}},
\end{align*}
which proves \cref{eq:reuse-amortized-bias}.
\end{proof}

The final term in \cref{eq:reuse-amortized-bias} accounts for the conditional dependence introduced by measurement reuse. This worst case result establishes convergence of the implemented update to a stationary neighborhood, but does not imply faster convergence than plain SGD. Such a comparison would require additional assumptions relating the preconditioner to the curvature of the objective. The advantage over SGD in the numerical experiments is an empirical per shot result rather than a consequence of this bound.
\section{Numerical Details}
\label{app:numerical_details}

\subsection{Pauli--Lindblad Noise Model}
\label{app:noise-model}

The local-SLD method does not assume a particular noise model. In our experiments, we use a gate-local Pauli--Lindblad model based on \citet{van2023probabilistic}. After each $m$-qubit gate, $m\in\CurB{1,2}$, we apply the channel generated by
\begin{align*}
    \cL_{\eta}^{(m)}(\rho) = \sum_{P\in\cP_m\setminus\CurB{I^{\otimes m}}} \lambda_P
    \left(P\rho P-\rho\right),
    \qquad \cP_m=\CurB{I,X,Y,Z}^{\otimes m},
\end{align*}
where $\cL_{\eta}^{(m)}$ is the Pauli--Lindblad generator (Liouvillian) and $\lambda_P\ge0$ is the rate associated with Pauli generator $P$. The noise acts only on the qubits involved in the preceding gate. Thus a one-qubit gate has three nonidentity Pauli generators, while a two-qubit
gate has $15$.

For the uniform-rate model, we set $\lambda_P=\eta$ for every nonidentity generator. The additional nonuniform-rate comparison is described in \cref{app:random-noise}.

The individual Pauli generators commute as superoperators, so the full channel can be implemented by composing the corresponding stochastic Pauli channels. For each generator,
\begin{align*}
    \exp\left(\cL_P\right)(\rho)
    &= (1-p_P)\rho+p_PP\rho P, & p_P &= \frac{1-e^{-2\lambda_P}}{2},
\end{align*}
where
\begin{align*}
    \cL_P(\rho) = \lambda_P \left( P\rho P-\rho \right).
\end{align*}

\subsection{Experimental Configurations}
\label{app:experimental-configurations}

The approximation-quality experiments use a $6$-qubit, depth-$4$ circuit. The full mixed-state SLD-QFIM is computed directly and used as the reference. The population metrics are averaged over $10$ random parameter initializations and contain no measurement shot noise, and the regularized update directions use $\mu=0.1$. Unless otherwise stated, block-local SLD-QNG uses $r=1$ and $k_S=3$. The measurement counts in \cref{fig:rk-hierarchy}(c) are conservative product-Pauli setting counts per metric refresh, not circuit shot counts.

The main finite-shot experiment uses a $12$-qubit, depth-$6$ circuit with $p=144$ parameters and noise strength $\eta=0.0005$. Because gate-local noise is applied after every gate, the larger and deeper circuit accumulates more noise. So we use a generator rate smaller than the $6$-qubit approximation case, which considers rates up to $\eta=0.005$.  The metric is refreshed every $R_{\rm ref}=10$ iterations. All methods optimize the same noisy objective and use the same initial parameters. Gradient evaluations use the same shot allocation across methods. At block-local metric-refresh iterations, the shifted response measurements also provide the gradient, so no additional gradient measurements are needed. Further details are given in \cref{app:finite-shot-accounting}.

All numerical experiments were implemented in Python using Qiskit (v1.4.3), with noisy and finite shot circuit simulation performed using Qiskit Aer (v0.17.1)~\citep{javadi2024quantum}. All experiments were run on a multi-core CPU computing cluster.

\subsection{Baseline Metrics}
\label{app:baseline-metrics}

\begin{figure}[h]
    \centering
    \includegraphics[width=\linewidth]{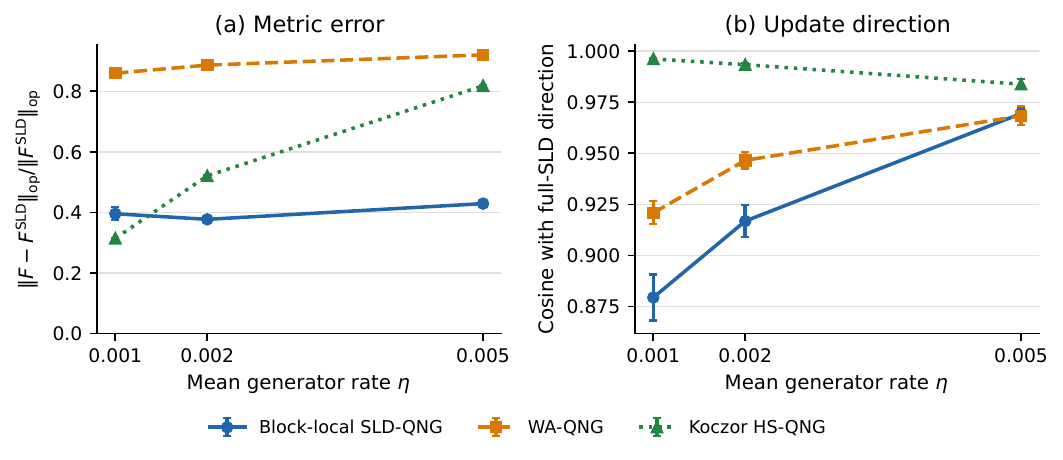}
    \caption{
       Approximation quality under nonuniform log-normal Pauli--Lindblad rates for the $6$-qubit, depth-$4$ circuit. For each value of $\eta$, results are averaged over $3$ random choices of the Pauli-generator rates and $10$ random parameter initializations. (a) Relative operator-norm error with respect to the full SLD-QFIM. (b) Cosine similarity with the regularized full-SLD update direction. Error bars show the standard error over parameter initializations after averaging over the $3$ rate choices.
    }
    \label{fig:random-rate-quality}
\end{figure}

We apply both baseline metric constructions to the noisy mixed states considered here as exact population quantities in \cref{fig:approx-quality,fig:random-rate-quality} and under finite-shot estimation in the optimization experiment in \cref{fig:finite-shot-convergence}. WA-QNG was originally evaluated numerically with exact metric quantities in noise-free circuits.

\paragraph{Hilbert--Schmidt QNG.}
For the Koczor--Benjamin baseline~\citep{koczor2022quantum}, we use the rescaled global Hilbert--Schmidt metric
\begin{align}
    F_{ij}^{\rm HS} =
    2\trace{
        \left(\partial_{\theta_i}\rho_\eta\right)
        \left(\partial_{\theta_j}\rho_\eta\right)
    }.
    \label{eq:hs-baseline}
\end{align}
At $\eta=0$, the unitary circuit used in our experiments produces a pure global state, for which $F^{\rm HS}$ coincides with the SLD-QFIM. For mixed states, $F^{\rm HS}$ is generally a surrogate rather than the exact SLD-QFIM. We evaluate it directly on the noisy state without virtual-distillation or other noise-mitigation procedures.

\paragraph{WA-QNG.}
WA-QNG~\citep{shi2026weighted} constructs a Hamiltonian-weighted metric from Hilbert--Schmidt metrics of reduced states. Writing
\begin{align*}
    H &= \sum_m h_mH_m, & \rho_m &= \ptrace{\supp(H_m)^c}{\rho_\eta},
\end{align*}
we use
\begin{align}
    F_{ij}^{\rm WA} = \frac{2}{\sum_m h_m^2} \sum_m h_m^2
    \trace{
        \left(\partial_{\theta_i}\rho_m\right)
        \left(\partial_{\theta_j}\rho_m\right)
    }.
    \label{eq:wa-baseline}
\end{align}
In the implementation, Hamiltonian terms with the same support are evaluated using the same reduced state. 

\subsection{Nonuniform random Pauli rates}
\label{app:random-noise}

We repeat the population-level comparison using fixed nonuniform Pauli--Lindblad rates. For each local Pauli generator, we draw
\begin{align*}
    a_P\sim\operatorname{LogNormal}(0,1)
\end{align*}
and rescale the resulting rates so that the mean generator rate on every gate support is $\eta$. The random and uniform models have the same total generator rate. The same relative rate profiles are used throughout the comparison.

At $\eta=0.002$ and $0.005$, block-local SLD-QNG has the smallest metric error among the tested approximations. At $\eta=0.001$, Koczor HS-QNG has the smallest error and also gives the highest direction cosine throughout the tested range. Together with \cref{fig:approx-quality}, this shows that the lower metric error of block-local SLD-QNG at the two larger rates persists under the tested nonuniform Pauli-generator rate profiles.

\subsection{Optimization hyperparameters}
\label{app:optimization-hyperparameters}

The optimization hyperparameters used in the main finite-shot experiment are listed in \cref{tab:optimization-hyperparameters}. They were selected in preliminary runs and then held fixed across all evaluation seeds and no seed-specific tuning was performed. All metric-based methods use $R_{\rm ref}=10$. Adam uses $\beta_1=0.9$, $\beta_2=0.999$, and $\epsilon_{\rm Adam}=10^{-8}$.

\begin{table}[h]
    \centering
    \small
    \caption{
    Hyperparameters for the $12$-qubit, depth-$6$ finite-shot experiment.
    A dash indicates that the parameter is not used.
    }
    \label{tab:optimization-hyperparameters}
    \begin{tabular}{lccc}
        \toprule
        Method & Step size $\alpha$ & Ridge $\mu$ & Score ridge $\gamma$ \\
        \midrule
        SGD                 & 0.3 & --      & --      \\
        Adam                & 0.25 & --      & --      \\
        Block-local SLD-QNG & 0.2 & 0.1 & 0.01\\
        WA-QNG              & 0.2 & 0.3 & --      \\
        Koczor HS-QNG       & 0.2 & 0.3 & --      \\
        \bottomrule
    \end{tabular}
\end{table}

\subsection{Finite-shot accounting}
\label{app:finite-shot-accounting}
We count one circuit shot for each state preparation and measurement. Two-copy overlap measurements count as two circuit shots per sample. 

The $12$-qubit, depth-$6$ experiment has $p=144$ parameters. Each parameter-shift gradient circuit uses $N_{\rm ps}=1536$ shots, and each iteration uses $N_{\rm energy}=1024$ shots to estimate the energy. An ordinary iteration costs
\begin{align*}
    N_{\rm grad} &= 2pN_{\rm ps}+N_{\rm energy} \\
    &= 2(144)(1536)+1024 = 443392
\end{align*}
circuit shots.

Block-local SLD-QNG uses radius-one windows, containing $2$ qubits at the boundaries and $3$ qubits in the interior, with $k_S=3$. To estimate the score-Gram matrices, we use $189$ distinct Pauli measurement settings after merging identical settings across the $12$ overlapping windows. This is the total number of settings shared by all blocks. For comparison, treating the windows independently would give $2(9)+10(27)=288$ settings. Repeating each shared setting for $128$ shots gives
\begin{align*}
    N_A = 189(128) = 24192
\end{align*}
circuit shots.

At metric-refresh iterations, we use the same shifted product-Pauli measurements to estimate both the response matrices and the energy gradient. At other iterations, the gradient is estimated by the usual parameter-shift rule. For each refresh, we use two shifts for each of the $12$ parameters in each of the $12$ blocks, with $2560$ shots per shifted block parameter. The total cost is
\begin{align*}
    N_{g,B} = 2(12)(12)(2560) = 737280
\end{align*}
circuit shots. Because these measurements also provide the gradient, no separate $442368$ shot gradient estimate is needed at a refresh iteration. The total cost of a block-local refresh iteration is therefore
\begin{align*}
    N_{\rm ref}^{\rm blk} &= N_{\rm energy}+N_A+N_{g,B} \\
    &= 1024+24192+737280 \\
    &= 762496
\end{align*}
circuit shots. Relative to an ordinary iteration, the additional geometry cost is
\begin{align*}
    N_{\rm geom}^{\rm blk} &= N_{\rm ref}^{\rm blk}-N_{\rm grad} \\
    &= 762496-443392 \\
    &= 319104.
\end{align*}
Using the same measurements for the response matrices and gradient is an implementation choice rather than a requirement of the block-local construction. The variant using an independent gradient batch is covered by \cref{thm:stationary-convergence}. The measurement-reuse variant used in the experiments is covered by \cref{thm:reuse-convergence}.

For WA-QNG, the reduced-state tangents are evaluated on the two-qubit supports of the Heisenberg terms. We collect $576$ full-system product-Pauli shadow snapshots for each shifted parameter value and reuse the same snapshots across all Hamiltonian supports. Hence
\begin{align*}
    N_{\rm geom}^{\rm WA} = 2p(576) = 165888.
\end{align*}

Koczor HS-QNG estimates the dense Hilbert--Schmidt metric of the full $12$-qubit state. Its $p(p+1)/2$ distinct symmetric entries each require $4$ shifted-state overlaps. We use $64$ samples per overlap and count the two state preparations in each overlap sample as two circuit shots. Therefore,
\begin{align*}
    N_{\rm geom}^{\rm HS} = \frac{p(p+1)}{2}(4)(64)(2) = 5345280.
\end{align*}
This is approximately $16.75$ times the additional geometry cost of block-local SLD-QNG. Koczor HS-QNG estimates all $p(p+1)/2=10440$ symmetric entries through separate overlap measurements, whereas the block-local estimator reuses local Pauli data across overlapping windows.

% \begin{table}[h]
%     \centering
%     \caption{
%     Circuit shots in the $12$-qubit, depth-$6$ experiment. The geometry column gives the additional shots beyond an ordinary gradient-and-energy iteration.
%     }
%     \label{tab:finite-shot-costs}
%     \begin{tabular}{lccc}
%         \toprule
%         Method
%         & Support
%         & Additional geometry
%         & Refresh iteration \\
%         \midrule
%         SGD
%         & -- & $0$ & $443392$ \\
%         Adam
%         & -- & $0$ & $443392$ \\
%         Block-local SLD-QNG
%         & $w_1(q_b)$
%         & $319104$
%         & $762496$ \\
%         WA-QNG (shadow)
%         & $\supp(H_m)$
%         & $165888$
%         & $609280$ \\
%         Koczor HS-QNG
%         & global
%         & $5345280$
%         & $5788672$ \\
%         \bottomrule
%     \end{tabular}
% \end

\begin{table}[h]
    \centering
    \small
    \setlength{\tabcolsep}{4pt}
    \caption{
    Circuit configurations, shots, and representative serial Qiskit Aer wall clock times in the $12$-qubit, depth-$6$ experiment. A circuit setting denotes one parameterized state preparation and measurement basis, independent of the number of repeated shots. The SGD and Adam rows report an ordinary iteration, while the metric-based rows report a refresh iteration. The geometry column gives the additional shots beyond an ordinary gradient and energy iteration. For WA-QNG, each one-shot shadow snapshot uses an independently sampled measurement basis and is counted as a separate configuration.}
    \label{tab:finite-shot-costs}
    \begin{tabular}{lccrrr}
        \toprule
        Method
        & Support
        & Circuit settings
        & Geometry shots
        & Iteration shots
        & Time (s) \\
        \midrule
        SGD
        & --
        & $867$
        & $0$
        & $443392$
        & $\approx 427$ \\
        Adam
        & --
        & $867$
        & $0$
        & $443392$
        & $\approx 430$ \\
        Block-local SLD-QNG
        & $w_1(q_b)$
        & $7104$
        & $319104$
        & $762496$
        & $\approx 734$ \\
        WA-QNG (shadow)
        & $\supp(H_m)$
        & $867+288(576)$
        & $165888$
        & $609280$
        & $\approx 686$ \\
        Koczor HS-QNG
        & global
        & $42627$
        & $5345280$
        & $5788672$
        & $\approx 5569$ \\
        \bottomrule
    \end{tabular}
\end{table}

The metric is refreshed every $R_{\rm ref}=10$ iterations. Over $150$ iterations, including the initial energy evaluation, the cumulative cost is
\begin{align*}
    N_{\rm total}^{(m)} = 1024+150N_{\rm grad}+15N_{\rm geom}^{(m)}.
\end{align*}
These are the circuit shots used on the horizontal axis of the finite-shot convergence plot.

\paragraph{Acquisition-setting scaling.}
For the one-dimensional nearest-neighbor ansatz, at fixed depth, radius and score cutoff, the conservative per-refresh setting count is $O(n)$ because each of the $O(n)$ parameter blocks requires a bounded number of local product-Pauli settings. Consider the radius-$1$ construction with complete local Pauli score spaces ($k_S=3$, since each window contains at most three qubits). The two boundary windows require $9$ settings each, while the $n-2$ interior windows require $27$ settings each. With $2d$ parameters per block, one unshifted score-Gram acquisition and two shifted response acquisitions per parameter give
\begin{align*}
    N_{\rm set} &= (1+4d)\left[2(9)+(n-2)27\right] \\
    &= (1+4d)(27n-36).
\end{align*}
For $d=6$, this becomes $N_{\rm set}=675n-900$. At $n=12$, the bracketed term is $288$, matching the independent-block score-Gram count above. This is a conservative schedule. The implemented acquisition uses the measurement sharing accounted for above. Combining the $O(n)$ setting count with the shot repetitions required by the concentration analysis gives the $O\left(n\varepsilon^{-2}\log(n/\delta)\right)$ shot bound in \cref{cor:fixed-locality-scaling}.

\subsection{Matched local-metric control}
\label{app:local-metric-control}

To isolate the contribution of the reduced-state SLD metric from locality and parameter blocking, we compare block-local SLD-QNG with a local Hilbert--Schmidt control using the same physical windows and parameter blocks. For window $w_b$ and block $\cB_b$, the control uses
\begin{align*}
    \left(F_b^{\rm local\text{-}HS}\right)_{ij}
    &= 2\trace{ \left(\partial_i\rho_{w_b}\right) \left(\partial_j\rho_{w_b}\right)
    },
    \qquad i,j\in \cB_b .
\end{align*}
The two methods use the same response measurements, learning rate, parameter-space ridge, refresh interval, acquisition schedule, and shot accounting.

\begin{figure}[t]
    \centering
    \includegraphics[width=\linewidth]{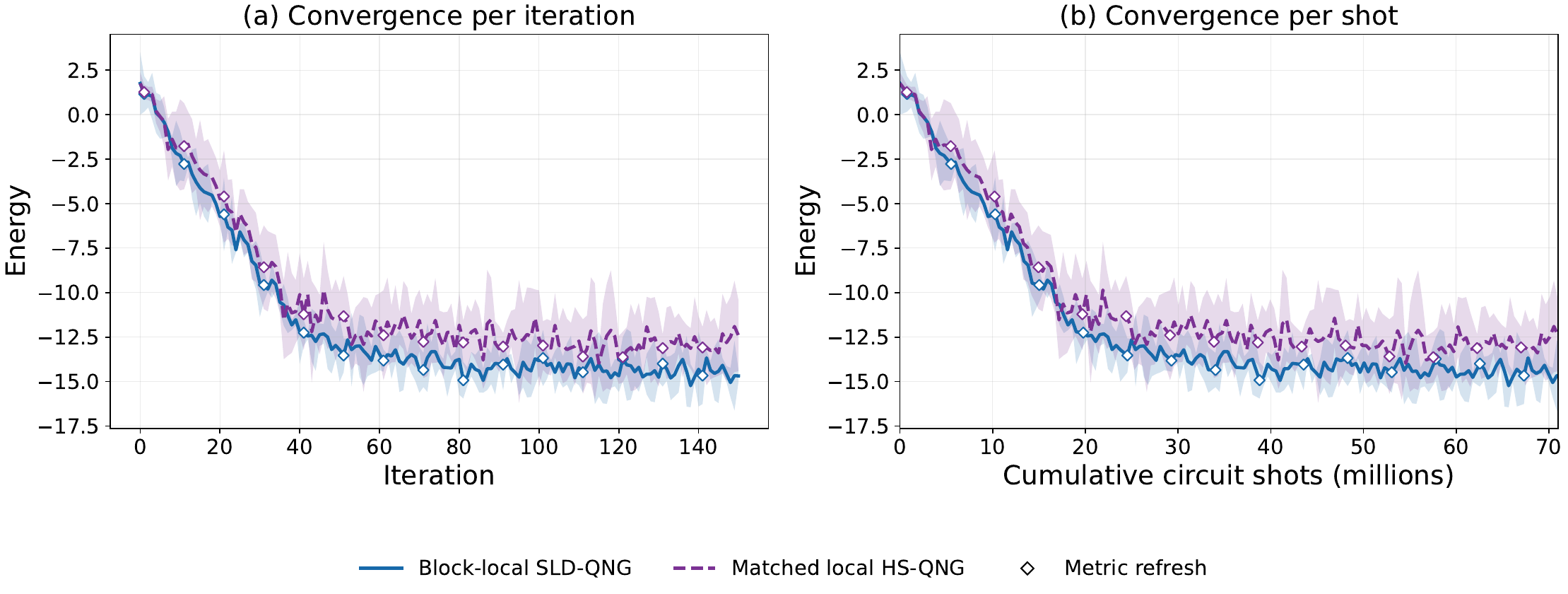}
    \caption{
    Matched finite-shot comparison for the $12$-qubit, depth-$6$ Heisenberg VQE instance at $\eta=5\times10^{-4}$. (a) Energy versus iteration. (b) Energy versus cumulative circuit shots, restricted to the largest budget reached by both methods. Both methods use the same physical windows, parameter blocks, optimization settings, refresh schedule, and measurement budget. Curves show means over $8$ seeds with pointwise $95\%$ confidence intervals and open diamonds mark metric-refresh iterations. The exact noiseless ground-state reference is $-20.568363$.
    }
    \label{fig:finite-shot-sld-hs-12q}
\end{figure}

As shown in \cref{fig:finite-shot-sld-hs-12q}, block-local SLD-QNG has lower mean energy over nearly all of the shared budget after the early iterations. At $70.99$ million shots, the mean energies are $-14.67$ for block-local SLD-QNG and $-12.42$ for local Hilbert--Schmidt QNG. This control indicates that locality and parameter blocking alone do not explain the improvement.

\subsection{Additional finite-shot controls}
\label{app:additional-finite-shot}

\begin{figure}[ht]
    \centering
    \includegraphics[width=\linewidth]{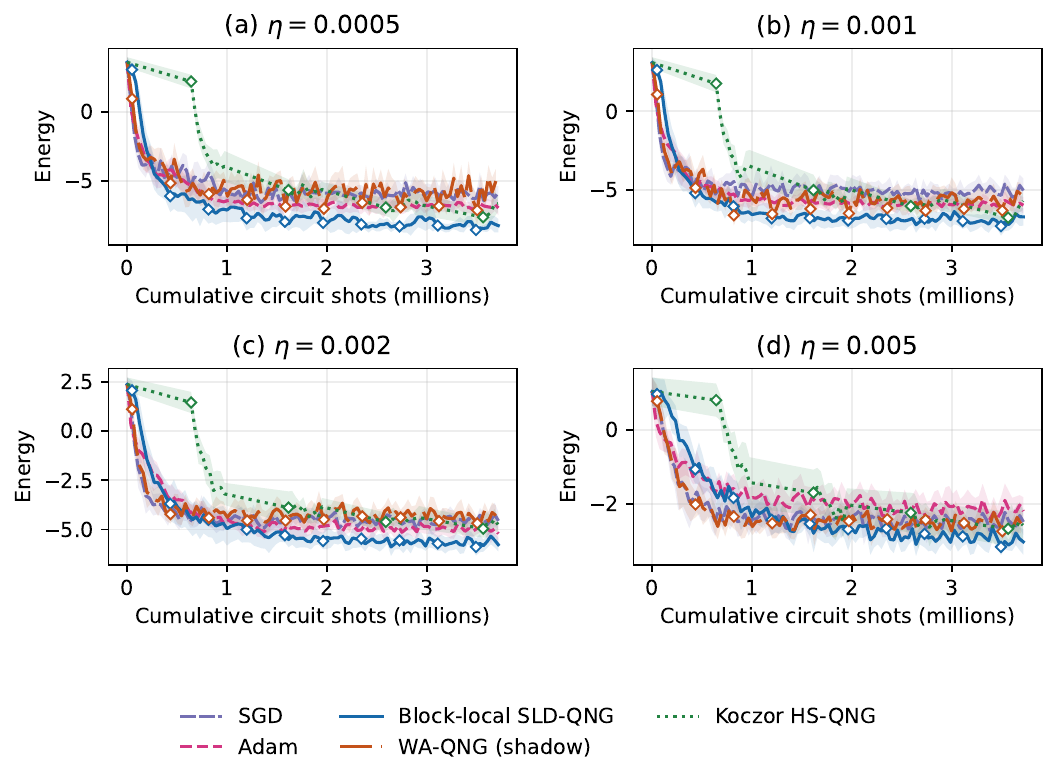}
    \caption{
    Finite-shot Heisenberg optimization at four Pauli--Lindblad generator rates. Curves show means over $10$ seeds, and shaded regions show two-sided $95\%$ confidence intervals. Open diamonds mark metric refreshes. Each panel is restricted to the cumulative-shot range shared by all methods. The exact noiseless ground-state reference is $-9.974309$.}
    \label{fig:finite-shot-noise-sweep}
\end{figure}

We further test the finite-shot behavior across a range of noise strengths, and on a different Hamiltonian. These experiments use the circuit-shot counting convention in \cref{app:finite-shot-accounting}. All energy, gradient, and metric-estimation measurements are included in the cumulative shot count. Unless stated otherwise, we use the same optimization hyperparameters as in \cref{tab:optimization-hyperparameters}.

\paragraph{Noise-strength sweep.}
We perform finite-shot Heisenberg optimization with the $6$-qubit, depth-$4$ circuit at $\eta\in\CurB{0.0005,0.001,0.002,0.005}$.

\cref{fig:finite-shot-noise-sweep} shows that block-local SLD-QNG reaches lower mean energies over much of the shared shot range, although the size of the advantage varies with noise strength. At $\eta=0.005$, several methods reach similar energy plateaus. These results show that its finite-shot performance is not tied to a single noise rate, but the improvement is not uniform across the tested range.

\paragraph{Transverse-field Ising model.}
\begin{figure}[H]
    \centering
    \includegraphics[width=0.75\linewidth]{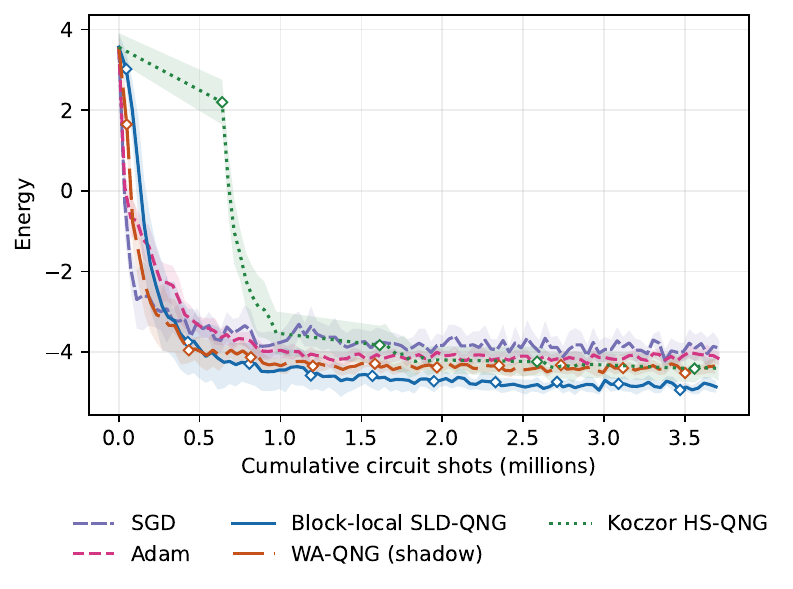}
    \caption{
    Finite-shot optimization for the $6$-qubit TFIM instance as a function of cumulative circuit shots. Curves show means over $10$ seeds, shaded regions show two-sided $95\%$ confidence intervals, and open diamonds mark metric refreshes. The plot is restricted to the budget shared by all methods. The exact noiseless ground-state reference is $-5.522030$.
    }
    \label{fig:finite-shot-tfim}
\end{figure} 

We also consider the transverse-field Ising Hamiltonian
\begin{align*}
    H_{\rm TFIM} = \sum_{i=0}^{n-2} Z_iZ_{i+1} + 0.5\sum_{i=0}^{n-1}X_i
\end{align*}
with open boundary conditions. We use the same $6$-qubit, depth-$4$ circuit at $\eta=0.0005$ and the same circuit-shot accounting convention.

\Cref{fig:finite-shot-tfim} shows that block-local SLD-QNG achieves lower mean energy than SGD over most of the shared shot range and remains competitive with Adam, Koczor HS-QNG, and WA-QNG.

\subsection{Shot-free SLD oracle comparison}
\label{app:sld-oracle-control}

We next isolate the effect of parameter blocking from finite-shot estimation. For the $6$-qubit, depth-$4$ Heisenberg instance at $\eta=5\times10^{-4}$, we compare full-SLD-QNG with an exact global block-diagonal-SLD oracle. Given the parameter partition $\CurB{\cB_b}_{b=1}^{n_B}$, the global block-diagonal oracle uses
\begin{align}
    F_{\rm BD}^{\rm global} &= \bigoplus_{b=1}^{n_B} \left[F^{\rm SLD}\right]_{\cB_b\cB_b},
    & E_{\rm cross} &= F^{\rm SLD}-F_{\rm BD}^{\rm global}.
\end{align}
Thus the two metrics differ only through the cross-block entries in $E_{\rm cross}$.

Both methods use the exact noisy objective, exact gradients, exact population SLD metrics, and the same initializations and optimization settings. No measurement sampling is used. Because these shot-free oracles do not have a circuit-shot budget, we report energy against iteration rather than cumulative circuit shots. The corresponding finite-shot comparison for the same circuit and noise rate is shown in \cref{fig:finite-shot-noise-sweep}(a).

\begin{figure}[ht]
    \centering
    \includegraphics[width=0.75\linewidth]
    {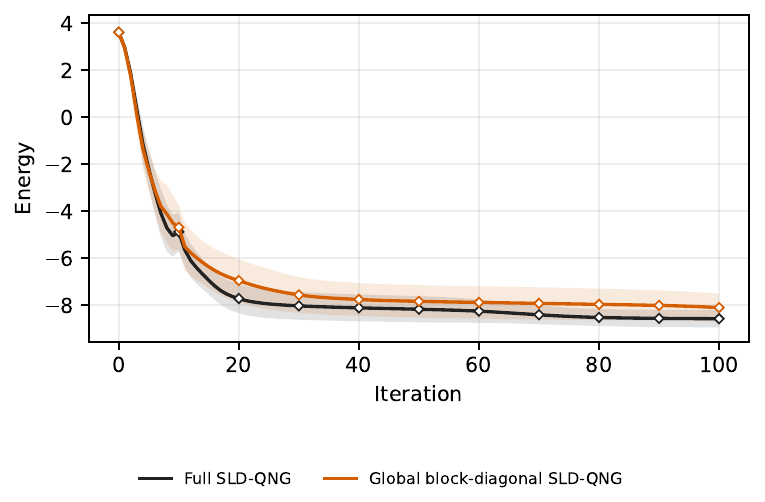}
    \caption{
    Shot-free SLD oracle comparison for the $6$-qubit, depth-$4$ Heisenberg instance at $\eta=5\times10^{-4}$. Full SLD-QNG uses the complete population SLD-QFIM, while global block-diagonal-SLD-QNG removes cross-block entries. Curves show means over $10$ seeds, shaded regions show pointwise $95\%$ confidence intervals and open diamonds mark metric refreshes. The exact noiseless ground-state reference is $-9.974309$.
    }
    \label{fig:sld-oracle-control}
\end{figure}

As shown in \cref{fig:sld-oracle-control}, full-SLD-QNG reaches lower mean energies later in the optimization. Thus, the omitted cross-block couplings have a modest effect
in this setting. We perform this oracle comparison at six qubits, where repeated construction of the exact full SLD-QFIM is computationally tractable.

\subsection{$16$-qubit finite shot experiment}

\begin{figure}[t]
    \centering
    \includegraphics[width=\linewidth]{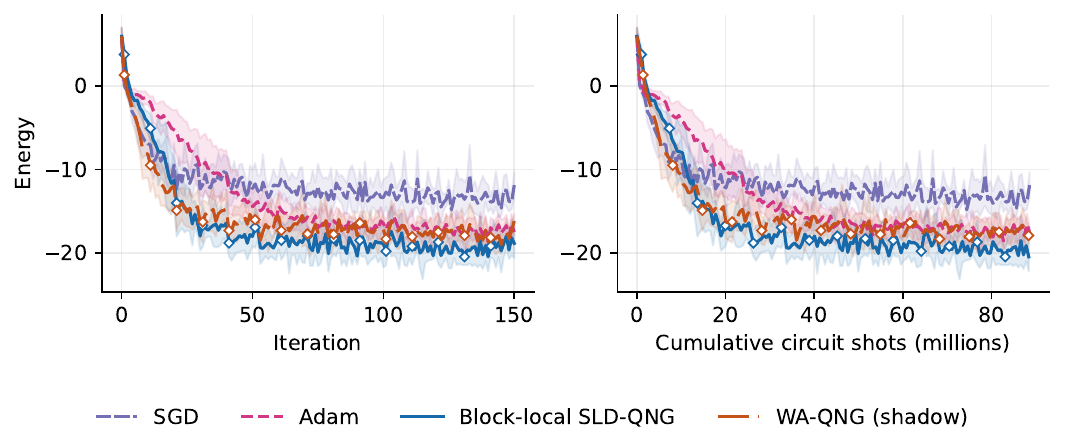}
    \caption{
    Finite-shot VQE optimization for the $16$-qubit, depth-$6$ Heisenberg
    instance over $8$ seeds. Left: Energy versus
    iteration. Right: Energy versus cumulative circuit shots, restricted to the
    largest budget reached by all methods. Curves show mean energies, shaded regions show pointwise $95\%$ confidence intervals, and diamond markers indicate metric refreshes.
    The exact noiseless ground-state reference is $-27.646949$.
    }
    \label{fig:finite-shot-16q}
\end{figure}

We further evaluate the method on a $16$-qubit, depth-$6$ Heisenberg instance with $p=192$ parameters and Pauli--Lindblad rate
$\eta=5\times10^{-4}$. We refresh the metric every $10$ iterations. All energy, gradient and metric-estimation measurements are included in the cumulative shot count. As shown in \cref{fig:finite-shot-16q}, block-local SLD-QNG achieves the lowest mean energy over most of the common shot range among the methods evaluated in
this experiment.

Koczor HS-QNG is omitted from this experiment because its dense global metric contains $p(p+1)/2=18528$ distinct entries and would require approximately $9.49\times10^6$ circuit shots per metric refresh under the overlap allocation used in the $12$-qubit experiment. It remains included in the smaller-system
comparisons. These results provide additional evidence that the finite-shot advantage persists on a larger instance, but do not constitute an empirical scaling result.

\end{document}